\documentclass[aps,prd,reprint,floatfix,groupedaddress,amsmath,amssymb]{revtex4-2}

\usepackage{slashed,booktabs,graphicx,microtype,xcolor}
\usepackage{pgfplots}
\usepgfplotslibrary{fillbetween}
\pgfplotsset{
	compat=1.17,
	charm axis/.style={
		axis lines=left, grid=major, grid style={gray!20},
		tick align=outside, tick label style={font=\small},
		label style={font=\small}, legend style={
			font=\footnotesize, draw=none, fill=white, legend cell align=left},
	},
	local charm/.style={blue!55!black, thick},
	energy charm/.style={red!65!black, thick, dashed},
	no mass cut/.style={black!65, thick, densely dotted},
}
\usepackage[unicode,hidelinks]{hyperref}
\hypersetup{
	pdftitle={Testing the QCD instanton interpretation of the ATLAS isotropic excess with charm production},
	pdfauthor={Antonio Capolupo and Gabriele Pisacane},
	pdfsubject={Finite-mass charm in QCD instanton events at the LHC}
}
\DeclareMathOperator{\Tr}{Tr}
\DeclareMathOperator{\logit}{logit}
\newcommand{\dd}{\mathrm{d}}
\newcommand{\mc}{m_c}
\newcommand{\st}{S_{\mathrm T}}
\newcommand{\ntrk}{N_{\mathrm{trk}}}
\newcommand{\mch}{M_{\mathrm{ch}}}
\newcommand{\gev}{\,\mathrm{GeV}}
\newcommand{\pL}{P_{\mathrm L}}
\newcommand{\pR}{P_{\mathrm R}}

\begin{document}
	
	\title{Testing the QCD instanton interpretation of the\texorpdfstring{\\}{ }
		ATLAS isotropic excess with charm production}
	\author{Antonio Capolupo}
	\email{capolupo@sa.infn.it}
	\author{Gabriele Pisacane}
	\email{gpisacane@unisa.it}
	\affiliation{Department of Physics E.\ R.\ Caianiello, University of Salerno,
		and INFN, Gruppo Collegato di Salerno, Via Giovanni Paolo II 132, 84084 Fisciano (SA), Italy}
	
	\begin{abstract}
	ATLAS has observed an excess of events in which low-momentum
charged particles are emitted nearly uniformly in all directions.
In this work, we estimate how much charm these events are expected
to contain under the assumption that the excess is due to
instantons in quantum chromodynamics.
We compare two descriptions of charm production. In the first,
adopted by ATLAS, every instanton-induced transition produces
a charm--anticharm pair together with light quarks and gluons.
In the second, the nonzero mass of the charm quark also allows
transitions in which only light quarks and gluons are produced.
We calculate the relative probabilities of the two processes
and simulate the subsequent evolution of the quarks and gluons
until hadrons are formed. We then determine the fraction of
events containing at least one \(D^0\to K^-\pi^+\) decay or
its charge conjugate, excluding \(D\) mesons originating from
the decay of hadrons containing a bottom quark.
In our reference calculation, out of every thousand selected
signal events, the first description predicts about $23$ events
containing one of these decays, whereas the second predicts
just over three. We propose measuring this fraction in both
the signal region and the control regions of the ATLAS analysis
to distinguish experimentally between the two hypotheses.
	\end{abstract}

	\maketitle
	
	\section{Introduction}

	In proton--proton collisions at \(\sqrt{s}=13\,\mathrm{TeV}\), ATLAS
has observed an excess of events in which low-momentum charged
particles are emitted nearly uniformly in all directions~\cite{ATLAS}.
The data correspond to an integrated luminosity of
\(1.6\,\mathrm{nb}^{-1}\). A fit that includes a contribution from
QCD instantons attributes \((3.9\pm1.1)\times10^3\) events in the
signal region to this process. The significance of the excess is
\(3.5\sigma\) with the nominal background correction and \(3.0\sigma\)
with the alternative correction based on EPOS.

Two events can have nearly identical angular distributions of
charged particles even if only one of them contains a charmed
hadron. Consider, for example, a \(D^0\) meson that decays into a
kaon and a pion. The momenta of these two particles allow us to
reconstruct the mass of the parent meson. We can therefore use
the same tracks that ATLAS used to study the shape of the events
to investigate the charm content of the excess.

We compare two descriptions of charm production in instanton
transitions. The first is the one adopted by ATLAS to simulate
the signal. In this model, based on the work of Khoze, Krauss,
and Schott (KKS), every transition produces gluons and four
quark--antiquark pairs, \(u\bar u\), \(d\bar d\), \(s\bar s\),
and \(c\bar c\)~\cite{ATLAS,KKS,KMS}. We refer to the \(c\bar c\)
pair produced at this stage as a primary charm pair.

In the second description, we allow two processes to occur. In
the first, the instanton produces a primary charm pair together
with the light quarks and gluons, as in the ATLAS simulation.
In the second, it produces only the light quarks and gluons.
Both processes are possible because the charm zero mode of the
instanton can be saturated either by the outgoing charm quark
and antiquark or by the charm mass term~\cite{KKS,tHooft,SchaferShuryak}.

Following the searches for instantons at HERA~\cite{H1}, proposals
for the LHC have considered displaced decays of heavy
hadrons~\cite{Amoroso}, jet correlations, rapidity gaps, and forward
protons~\cite{Guin,KhozeGap,Tasevsky}. More recently, Lu studied
the competition between the two processes described
above~\cite{Lu}. In his reference calculations, the fraction of the
semiclassical weight associated with a primary charm pair rises
from \(18\)--\(20\%\) at a partonic mass of \(20\gev\) to
\(46\)--\(55\%\) at \(50\gev\). He also showed how the relative color
orientation of the instanton and anti-instanton affects these
weights and proposed measuring charm production as a function
of the reconstructed energy scale of the event.

A primary charm pair need not give rise to a \(D^0\) meson.
Conversely, a \(D^0\) meson can form even when the instanton
produces only light quarks and gluons, since a gluon can split
into a \(c\bar c\) pair during the subsequent parton shower.
Building on Lu's work, we simulate the two processes separately,
from the initial transition to the formation and decay of hadrons.
For each description, we calculate the fraction of events containing
at least one \(D^0\to K^-\pi^+\) decay or its charge conjugate,
\(\bar D^0\to K^+\pi^-\).

Even when the invariant mass of the partonic system is well above
\(2m_c\), the charm pair can be produced close to threshold.
The energy available to it depends on how much the six light
quarks and the gluons carry away. In our reference calculation,
we take the squared matrix element for the light partons to be
constant at fixed partonic mass and gluon multiplicity. Their
momenta are then distributed according to Lorentz-invariant
phase space. For the charm pair, we take into account both the
quark mass and the chiral structure of the instanton vertex. We
use the same differential weights to calculate the relative
probabilities of the two processes and to generate the parton
momenta in the simulation.

We repeat the calculation giving greater weight to light
quark--antiquark pairs with larger invariant masses. In a third
calculation, we also favor more energetic gluons. To separate the
two effects of the charm mass, we vary the mass in the zero-mode
insertion independently of the mass that sets the threshold for
pair production.

In the reference calculation, we use the KKS distribution of
partonic masses. For each instanton size, we evaluate the weights
of both processes at the same stationary value of the separation
between the instanton and anti-instanton. We then study how the
relative color orientation affects these weights and how the
results change when we determine the separation independently
for each process.

We require both the kaon and the pion to pass the track selection
and exclude \(D\) mesons from bottom-hadron decays. We count each
event only once. We compare highly isotropic events with similar
numbers of charged tracks, scalar sums of track transverse momenta,
and invariant masses of the charged-track system. In our reference
simulation, about 23 out of every thousand selected signal events
contain one of the two decays if every transition produces a
primary charm pair. When both processes contribute, this number
falls to just over three.

Ordinary hadronic collisions also produce \(D^0\) mesons and thus
contribute to the same peak in the \(K\pi\) invariant mass
distribution. We therefore propose measuring the fraction of events
containing the decay in both the signal region and the control
regions of the ATLAS analysis. Once differences in the event
selection are taken into account, the control samples would give
an estimate of the background contribution in each of the six
bins of the signal region.

The overall instanton production rate is subject to considerable
theoretical uncertainty~\cite{Mangano}. A joint fit could use the
total event counts to constrain this rate and the fractions of
events containing a \(D^0\) decay to test the two descriptions
of charm production.

Section~\ref{sec:topology} explains how the two processes arise
from the instanton zero modes. In Sec.~\ref{sec:emission} we derive
the emission weights for a massive charm pair and study the effects
of the source size and the recoil of the light partons. In
Sec.~\ref{sec:partonic} we examine how the primary charm fraction
depends on the charm mass, the relative color orientation, and the
separation between the instanton and anti-instanton.
Section~\ref{sec:prompt-charm} presents the simulation results and
the proposed measurement. We give our conclusions in
Sec.~\ref{sec:conclusions}. Appendices~\ref{app:implementation},
\ref{app:mc}, and \ref{app:validation} describe the semiclassical
integrals, the event generation, and the validation of the results,
respectively.

	\section{Charm and QCD topology}
	\label{sec:topology}
	
	The fermionic content of the instanton vertex originates from the
	relation between gauge-field topology and quark chirality. Denote the
	topological charge by \(Q=\int\dd^4x\,q(x)\), with
	\(q=g_s^2 G^a_{\mu\nu}\widetilde G^{a\mu\nu}/(32\pi^2)\),
	where \(g_s\) is the strong coupling and \(\widetilde G^{a\mu\nu}\)
	is the dual gluon field strength. For \(N_f\) quark flavors, the
	singlet axial current \(J_5^\mu=\sum_f\bar q_f\gamma^\mu\gamma_5 q_f\)
	satisfies the anomalous Ward identity
	\begin{equation}
		\partial_\mu J_5^\mu =
		2i\sum_f m_f\bar q_f\gamma_5 q_f+2N_f q(x).
		\label{eq:ward}
	\end{equation}
	In the massless limit, a transition of charge \(Q\) changes the
	axial charge by \(2N_f Q\). For a single instanton, the index theorem
	and the definite duality of the gauge field imply one normalizable
	chiral zero mode per flavor \cite{tHooft,SchaferShuryak,BPST}.
	Amputating the zero-mode propagator gives the fermion insertion in
	the 't Hooft vertex; the anti-instanton yields the opposite chirality.
	Charm counting is inclusive with respect to these two chiralities.
	
	For a massive flavor, the connection between the zero mode and an
	external pair is most readily seen in the fermionic functional integral.
	Expand the Euclidean charm fields in eigenmodes of the massless Dirac
	operator, including the normalized zero mode \(\psi_0\). Writing
	\(c=a\psi_0+\cdots\) and \(\bar c=\bar a\psi_0^\dagger+\cdots\),
	the zero-mode contribution to the action is \(\mc\bar a a\), where
	\(a,\bar a\) are independent Grassmann coefficients. With the measure
	normalized by \(\int\dd\bar a\,\dd a\,a\bar a=1\), one obtains
	\begin{equation}
		\begin{aligned}
			\int\dd\bar a\,\dd a\,e^{-\mc\bar a a}&=\mc,\\
			\int\dd\bar a\,\dd a\,a\bar a\,e^{-\mc\bar a a}&=1.
		\end{aligned}
		\label{eq:zero-saturation}
	\end{equation}
	The same zero mode can thus be saturated either by the mass term
	or by two external fermion fields. In the dimensionless instanton
	measure, the former contributes \(\mc\rho\), while amputation in
	the latter case yields a vertex with the chirality of
	\(\bar c_{\mathrm R}c_{\mathrm L}\) or its conjugate. Taking
	\(u,d,s\) to be massless requires an external pair for each light
	flavor at this order. The 't Hooft interaction therefore admits
	both six- and eight-fermion terms, the former proportional to
	\(\mc\) \cite{tHooft,SchaferShuryak}.
	
	To relate these two terms to a production rate, we use the
	semiclassical instanton--anti-instanton representation of the forward
	amplitude in the optical theorem. The isolated instanton and
	anti-instanton modes have opposite chirality. Projecting the massless
	Euclidean Dirac operator onto their span gives vanishing diagonal
	elements by chirality and opposite-conjugate off-diagonal elements by
	antihermiticity. The dimensionless overlap is denoted by \(\omega\). For equal sizes \(\rho=\bar\rho\), multiplying
	the projected massive operator by \(\rho\) gives the leading
	two-mode matrix
	\begin{equation}
		\begin{pmatrix}
			x & \omega \\
			-\omega^* & x
		\end{pmatrix},
		\qquad x=\mc\rho.
		\label{eq:block}
	\end{equation}
	The determinant is \(x^2+|\omega|^2\). At leading semiclassical
	order we identify the two contributions using the mass-saturation
	prescription of KKS (their Eqs.~(57)--(59)): for
	\(0<m_f\rho\lesssim1\), removing a primary heavy-flavor pair replaces
	the squared massless overlap with the squared mass insertion
	\cite{KKS}. For charm and three light flavors, the corresponding
	fermionic weights are
	\begin{equation}
		W_{0c}=x^2|\omega|^6,\qquad
		W_{c\bar c}^{(0)}=|\omega|^8.
		\label{eq:reference-weights}
	\end{equation}
	The light-quark pairs are common to both channels, as are the
	gauge action and initial-state factors at fixed geometry. These
	contributions cancel in the conditional charm fraction. The
	finite-mass correction to the open-pair weight is developed in
	Sec.~\ref{sec:emission}.
	
	We denote the instanton--anti-instanton separation by \(R\), and
	write \(\xi=R/\rho\). The massless overlap in the most attractive color
	orientation is
	\begin{equation}
		\begin{aligned}
			\omega(\xi) &= \frac{3\pi}{8 z^{3/2}}\,
			{}_2F_1\!\left(\frac32,\frac32;4;1-z^{-2}\right),\\
			z &= \frac{2+\xi^2+\xi\sqrt{\xi^2+4}}{2}.
		\end{aligned}
		\label{eq:overlap}
	\end{equation}
	For a prescription \(K\) that modifies the open-pair weight, the hard
	charm fraction becomes
	\begin{equation}
		F_c(M;K)=\frac{\omega^2(\xi)\,K}
		{\omega^2(\xi)\,K+x^2},
		\qquad M=\sqrt{\hat s}.
		\label{eq:branch}
	\end{equation}
	Setting \(K=1\) includes the mass insertion but retains the massless
	overlap in the open channel. Equation~\eqref{eq:branch} refers to
	primary charm, before the additional production of heavy flavors
	through showering or parton interactions. A determinant factor common to both channels cancels at fixed
	geometry. Inside a size integral it would also change the radial
	weight. We use the four-flavor one-loop measure in
	Eqs.~\eqref{eq:valley-action} and~\eqref{eq:prefactors}. The isolated
	massive determinant \cite{Dunne} does not supply the interacting
	valley determinant and its source-dependent cuts \cite{Lu}.
	The open-channel prescriptions below model this remaining mass dependence.
	
	\section{Finite-mass pair emission}
	\label{sec:emission}
	
	\subsection{Local chiral propagation}
	
	Following the free local diagnostic also discussed in Ref.~\cite{Lu},
	we examine the mass dependence of the overlap in the
	large-separation limit, treating the vertices as point sources a
	distance \(R\) apart and connecting them by free charm propagators.
	For the chiral current \(J_{\mathrm L}=\bar c\pL c\), with
	\(\pL=(1-\gamma_5)/2\) and \(\pR=(1+\gamma_5)/2\),
	the connected Euclidean correlator reads
	\begin{equation}
		C_m(R)=-N_c\,\Tr\!\left[
		\pL S_m(R)\pR S_m(-R)\right].
		\label{eq:euclideanCorr}
	\end{equation}
	Here \(N_c=3\) is the number of colors and \(\Tr\) denotes the
	spinor trace. Writing \(m\) for the fermion mass (set to \(\mc\)
	for charm), the Euclidean scalar and Dirac propagators are
	\begin{equation}
		\begin{aligned}
			G_m(R)&=\frac{m}{4\pi^2R}K_1(mR),\\
			S_m(R)&=(m-\gamma_\mu\partial_\mu)G_m(R).
		\end{aligned}
		\label{eq:propagator}
	\end{equation}
	Here \(K_\nu\) is a modified Bessel function. The cross terms and the
	scalar mass contribution in the spin trace vanish by chirality. Thus
	\(C_m=2N_c[G'_m(R)]^2\), with
	\(G'_m(R)=-m^2 K_2(mR)/(4\pi^2R)\). Dividing by the massless result gives
	\begin{equation}
		K_R(y)=\frac{C_m(R)}{C_0(R)}
		=\left[\frac{y^2 K_2(y)}{2}\right]^2,
		\qquad y=mR.
		\label{eq:bessel}
	\end{equation}
	This radial factor also applies to a local, nonderivative bilinear
	\(\bar c\Gamma\pL c\) contracted with its conjugate, provided
	\([\Gamma,\gamma_5]=0\) and the massless contraction is nonzero.
	Chirality removes the scalar part of each propagator. All remaining
	mass dependence is radial, since the spin and color tensor is
	independent of \(m\).
	
	The factor decreases monotonically from \(K_R(0)=1\), since
	\(\dd[y^2K_2(y)]/\dd y=-y^2K_1(y)\). Its small-\(y\) expansion
	begins with \(1-y^2/2+O(y^4\log y)\), whereas for \(y\gg1\) it
	approaches \(\pi y^3e^{-2y}/8\). Matching the massless normalization
	to \(\omega^2(\xi)\), we use \(K_R(\mc R)\) in
	Eq.~\eqref{eq:branch}. The radial factor is exact for free propagation
	between local sources. The finite extent of the sources at
	\(\xi\simeq1.6\) and the mass dependence of the separation saddle
	are investigated in Secs.~\ref{sec:source-profile} and
	\ref{sec:partonic-checks}, respectively.
	
	\subsection{Scalar cut at fixed invariant energy}
	
	The Euclidean correlator characterizes propagation at a given
	separation, but the energy available to a physical charm pair is
	limited by the accompanying light partons. To incorporate this
	constraint, consider a pair of invariant mass squared
	\(s_c=(p_c+p_{\bar c})^2\) produced at fixed total invariant mass
	\(M\). Projecting onto the chiral-scalar channel gives the same
	color-stripped spin sum for either chirality
	\begin{equation}
		\begin{aligned}
			\sum_{\rm spins}|\bar u(p_c)\pL v(p_{\bar c})|^2
			&=\Tr[(\slashed{p}_c+m)\pL(\slashed{p}_{\bar c}-m)\pR]\\
			&=s_c-2m^2 .
		\end{aligned}
		\label{eq:trace}
	\end{equation}
	The two-body phase-space integral contributes the velocity factor
	\(\sqrt{1-4m^2/s_c}\). At fixed \(s_c\), the normalized kernel
	for this channel is
	\begin{equation}
		K_{\rm pair}(s_c,m)=
		\Theta(s_c-4m^2)\sqrt{1-\frac{4m^2}{s_c}}\!
		\left(1-\frac{2m^2}{s_c}\right).
		\label{eq:pair}
	\end{equation}
	Close to the pair threshold, both the velocity and the chiral spin
	factor suppress emission. Equivalently, the leading free spectral
	density of the color-singlet current \(J_{\mathrm L}\) and its
	conjugate is
	\begin{equation}
		\begin{aligned}
			\varrho_m(s_c)={}&\frac{N_c}{16\pi^2}(s_c-2m^2)\\
			&\times\sqrt{1-4m^2/s_c}\,\Theta(s_c-4m^2),
		\end{aligned}
		\label{eq:chiral-spectral}
	\end{equation}
	where the expression is understood to vanish below threshold.
	Equation~\eqref{eq:pair} is the ratio
	\(\varrho_m(s_c)/\varrho_0(s_c)\) for \(s_c>0\).
	The local Euclidean result in Eq.~\eqref{eq:bessel} is a different
	weighted integral of the same free spectral density, as shown in
	Appendix~\ref{app:spectral}. The propagation and fixed-energy
	prescriptions consequently represent alternative treatments of
	the massive pair, rather than successive suppression factors.
	
	For the remaining \(n=6+n_g\) massless partons, we use a
	constant recoil matrix element and factorize the Lorentz-invariant
	phase space into pair, recoil and two-cluster phase spaces. Write
	\(v=s_c/M^2\) and \(w=s_{\rm recoil}/M^2\). The massless \(n\)-body
	recoil phase space is proportional to \(w^{n-2}\), so the recoil kernel is
	\begin{equation}
		J_n(v)=\int_0^{(1-\sqrt v)^2}\dd w\,
		w^{n-2}\sqrt{(1-v-w)^2-4vw}.
		\label{eq:jn}
	\end{equation}
	At fixed \(M\) and \(n\), the open-channel factor is
	\begin{equation}
		K_{M,n} =
		\frac{\displaystyle\int_{4r}^{1}\dd v\,
			(v-2r)\sqrt{1-4r/v}\,J_n(v)}
		{\displaystyle\int_0^1\dd v\,v J_n(v)},
		\qquad r=\frac{m^2}{M^2}.
		\label{eq:fixedm}
	\end{equation}
	The factor vanishes for \(M\leq2m\) and tends to one as \(m\to0\).
	In massless phase space the sum of all pair invariants equals
	\(M^2\). Before weighting by the charm current, the mean squared
	invariant mass of a particular pair is therefore
	\(2M^2/[(n+2)(n+1)]\). Expanding Eq.~\eqref{eq:fixedm} gives
	\begin{equation}
		K_{M,n} =
		1-2(n+1)(n+2)r+O(r^2|\log r|)
		\label{eq:expansion}
	\end{equation}
	at fixed \(n\). The coefficient grows quadratically with
	multiplicity, so \(m^2/M^2\) alone is a poor guide to the
	suppression near \(20\gev\). We evaluate the full integral at
	each multiplicity, normalize it to the massless chiral-scalar
	rate at that multiplicity, and then average over the reference
	Poisson law \(\mathcal P\) for the gluons,
	\(\overline K_M=\sum_{n_g}\mathcal P(n_g;\lambda_g)K_{M,6+n_g}\).
	
	The spin weight in Eq.~\eqref{eq:fixedm} distinguishes this cut from
	the constant-amplitude phase-space diagnostic of Ref.~\cite{Lu}.
	The two prescriptions developed here probe different aspects of the same
	finite-mass problem, with a common normalization to the massless
	overlap in Eq.~\eqref{eq:branch}. In particular, the on-shell cut
	makes explicit the competition for phase space among the outgoing
	partons.
	
	\subsection{Finite spatial extent of the chiral source}
	\label{sec:source-profile}
	
	The saddle geometries found in Sec.~\ref{sec:size-fold} have
	\(R/\rho\) close to \(1.5\), so the separation is comparable to the
	size of the sources. We examine the effect of their finite extent
	by assigning each vertex the Euclidean form factor of an isolated
	massless instanton in singular gauge \cite{Diakonov}. In terms of
	\(t=k\rho/2\), with \(k=|k_E|\), the form factor reads
	\begin{equation}
		\begin{aligned}
			{\cal F}(t)
			&= -t\frac{\dd}{\dd t}
			\bigl[I_0(t)K_0(t)-I_1(t)K_1(t)\bigr],\\
			{\cal F}(0)&=1,\qquad
			{\cal F}(t)\sim\frac{3}{4t^3}\quad(t\gg1).
		\end{aligned}
		\label{eq:source-profile}
	\end{equation}
	Here \(I_\nu\) and \(K_\nu\) are modified Bessel functions.
	We multiply the free charm propagator by \({\cal F}^2(k\rho/2)\),
	with one factor at each end. Chirality again selects the
	derivatives of the scalar propagators. The radial Fourier
	transform in four dimensions gives
	\begin{equation}
		\begin{aligned}
			H(x,\xi)
			&= \int_0^\infty \dd\kappa\,
			\frac{\kappa^3 J_2(\kappa\xi)}{\kappa^2+x^2}\,{\cal F}^2(\kappa/2),\\
			G'_{m,\rho}(R)
			&= -\frac{H(m\rho,R/\rho)}{4\pi^2 R\rho^2},
		\end{aligned}
		\label{eq:source-transform}
	\end{equation}
	where \(\kappa=k\rho\) and \(J_2\) is the ordinary Bessel function.
	The replacement for \(K_R\) in Eq.~\eqref{eq:branch} is
	\begin{equation}
		K_{\rm zm}(x,\xi)=
		\left[\frac{H(x,\xi)}{H(0,\xi)}\right]^2 .
		\label{eq:source-cut}
	\end{equation}
	The normalization to \(H(0,\xi)\) preserves the KKS massless overlap
	at each geometry and isolates the effect of the spatial profile on
	propagation. This construction uses the isolated-instanton form factor;
	it remains a Euclidean approximation to the interacting valley.
	
	\subsection{Changing the recoil weight at fixed energy}
	\label{sec:recoil-weight}
	
	The amount of energy available for charm emission depends on the
	momentum dependence of the light-parton amplitude. In addition to
	the phase-space recoil, we consider weights that favor larger light-pair
	invariant masses and gluon energies. We first assign each light pair
	the massless chiral-scalar spin
	weight of Eq.~\eqref{eq:trace}. Under a common rescaling of the
	recoil momenta the product \(s_{u\bar u}s_{d\bar d}s_{s\bar s}\)
	is homogeneous of degree three in \(s_{\rm recoil}\). Once the
	internal angles and energy fractions are integrated out, this
	weight multiplies the recoil phase space by a constant times
	\(s_{\rm recoil}^3\). A second variation includes one factor of
	the squared gluon energy per gluon in the recoil rest frame.
	It retains the energy dependence suggested by the classical gluon
	residue \cite{KKS} while averaging over color and angles.
	
	Write \(\nu=0,3,3+n_g\) for the power of \(s_{\rm recoil}\)
	in the three recoil weights. The change in the cut is
	\begin{equation}
		\begin{aligned}
			J_{n}^{(\nu)}(v)
			&= \int_0^{(1-\sqrt v)^2}\dd w\,w^{n-2+\nu}
			\sqrt{(1-v-w)^2-4vw}\\
			&= J_{n+\nu}(v),
			\qquad
			K_{M,n}^{(\nu)}=K_{M,n+\nu}.
		\end{aligned}
		\label{eq:recoil-weight}
	\end{equation}
	The constant from the internal recoil integral cancels against
	the massless result. All three choices use the same reference
	Poisson law for \(n_g\). Increasing \(\nu\) favors larger recoil
	invariant masses and leaves less energy for the heavy pair.
	Equation~\eqref{eq:fixedm} then imposes the charm threshold at
	the pair mass available in each configuration.
	
	The classical gluon residue in singular gauge is proportional to
	\(\rho^2\epsilon^\mu\bar\eta^a_{\mu\nu}p^\nu/g_s\), where
	\(\bar\eta^a_{\mu\nu}\) is the 't Hooft symbol and \(\epsilon^\mu\)
	is the gluon polarization \cite{KKS}. To model its energy dependence
	in the common hard center of mass, let \(P\) be the total four-momentum
	and \(Q\) the recoil momentum. We replace the recoil-frame energy
	\(p_g\cdot Q/\sqrt{Q^2}\) by \(p_g\cdot P/M\) in the gluon weight.
	The angular average of the resulting product at fixed \(Q\) is
	expressed through a boost polynomial \(B_{n_g}(h)\), where
	\(h=\lambda(1,v,w)/(4w)\) and
	\(\lambda(1,v,w)=(1-v-w)^2-4vw\). The recoil integral becomes
	\begin{equation}
		J^{\rm CM}_{n_g}(v)=\int_0^{(1-\sqrt v)^2}\dd w\,
		w^{7+2n_g}\sqrt{\lambda(1,v,w)} B_{n_g}(h).
		\label{eq:recoil-cm}
	\end{equation}
	Here \(B_0=1\) and \(B_1=1+4h/3\). For several gluons the
	polynomial includes their momentum-conservation correlations;
	its calculation is given in Appendix~\ref{app:recoil-normalization}.
	Substitution in Eq.~\eqref{eq:fixedm} gives the normalized
	massive cut. The resulting three recoil models, from phase space to the
	light-pair and gluonic weights, allow us to examine the role of
	momentum dependence in the emission kernel. They retain scalar and
	energy factors of the residues but do not evaluate the full correlated
	color and helicity amplitude. The spread between them therefore
	characterizes the dependence on the recoil model rather than bounding
	the full amplitude.
	
	\begin{figure*}[t]
		\centering
		
		\begin{tikzpicture}
			\begin{axis}[
				charm axis, width=.48\textwidth, height=49mm,
				xmin=20, xmax=50, xtick={20,30,40,50}, ymin=0, ymax=1,
				title={(a)}, title style={at={(0,1)}, anchor=south west, font=\small},
				xlabel={Partonic mass \(M\) (GeV)}, ylabel={Pair-emission factor},
				legend pos=south east,
				]
				\addplot[local charm] table[x=M,y=kR] {charm_saddle.dat};
				\addlegendentry{Local propagation}
				\addplot[energy charm] table[x=M,y=kM] {charm_saddle.dat};
				\addlegendentry{Fixed-energy cut}
			\end{axis}
		\end{tikzpicture}\hfill
		\begin{tikzpicture}
			\begin{axis}[
				charm axis, width=.48\textwidth, height=49mm,
				xmin=20, xmax=50, xtick={20,30,40,50}, ymin=0, ymax=.90, ytick={0,.2,.4,.6,.8},
				title={(b)}, title style={at={(0,1)}, anchor=south west, font=\small},
				xlabel={Partonic mass \(M\) (GeV)}, ylabel={Hard pair fraction \(F_c\)},
				legend pos=north west,
				]
				\addplot[name path=lower envelope, draw=none, forget plot]
				table[x=M,y=bandmin] {charm_saddle.dat};
				\addplot[name path=upper envelope, draw=none, forget plot]
				table[x=M,y=bandmax] {charm_saddle.dat};
				\addplot[blue!12] fill between[of=lower envelope and upper envelope];
				\addlegendentry{Input variation (local)}
				\addplot[no mass cut] table[x=M,y=base] {charm_saddle.dat};
				\addlegendentry{Mass insertion only}
				\addplot[local charm] table[x=M,y=local] {charm_saddle.dat};
				\addlegendentry{Local propagation}
				\addplot[energy charm] table[x=M,y=fixed] {charm_saddle.dat};
				\addlegendentry{Fixed-energy cut}
			\end{axis}
		\end{tikzpicture}
		\caption{(a) Suppression of pair emission from local propagation
			(\(K_R\)) and from the fixed-energy scalar cut (\(\overline K_M\)).
			(b) Fraction of hard transitions containing a \(c\bar c\) pair.
			The dotted curve sets \(K=1\) and includes the mass insertion.
			The shaded band shows how the local result varies as the mass
			parameter ranges from \(1.10\) to \(1.60\gev\) and \(R/\rho\)
			from \(1.50\) to \(1.70\). The envelope has no assigned
			confidence level.}
		\label{fig:theory}
	\end{figure*}
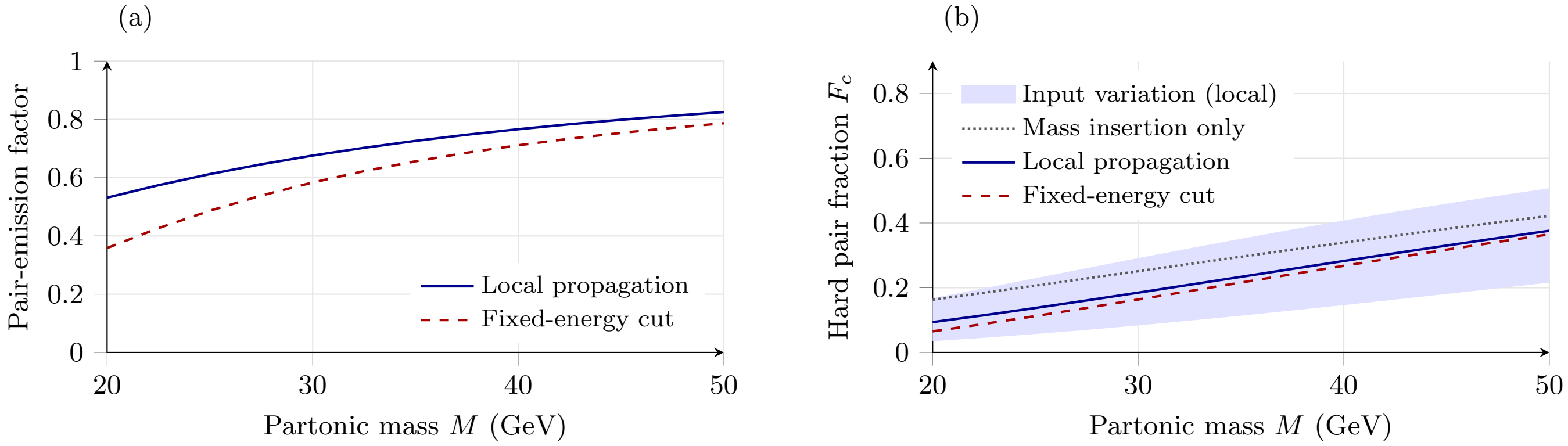
	
	\section{Partonic predictions}
	\label{sec:partonic}
	
	We begin with a fixed geometry at each partonic mass in
	\(20\leq M\leq50\gev\), using the rounded ATLAS template inputs
	\(\rho^{-1}=1.6\gev\) and \(\lambda_g=5.5\) at the lower end,
	and \(\rho^{-1}=3.1\gev\) and \(\lambda_g=6.8\) at the upper end
	\cite{ATLAS,KKS}, with linear interpolation in between. We set
	\(\xi=1.60\), within the range of KKS saddle separations, and use
	\(\mc=1.27\gev\) for both the insertion and the cut, close to
	\(\overline m_c(\overline m_c)\) \cite{PDG}. Since the overall
	instanton rate cancels in the conditional fraction, the dependence
	on the effective mass and separation can be studied directly in
	Fig.~\ref{fig:theory}.
	
	Larger instantons at the low-mass end enhance the mass-insertion
	channel relative to pair emission. At \(20\gev\), the primary-pair
	fraction is only \(16.3\%\) even with \(K=1\). Finite-mass
	propagation reduces it to \(9.4\%\), while the fixed-energy cut gives
	\(6.5\%\). Both prescriptions yield a rising fraction with \(M\).
	For the local calculation, varying the mass and separation over the
	ranges in Fig.~\ref{fig:theory} gives \(3.5\)--\(16.8\%\) at
	\(20\gev\) and \(21.6\)--\(50.7\%\) at \(50\gev\). These results
	motivate an investigation of the geometry dependence of the two
	weights beyond a fixed saddle.
	
	The partonic mass \(M\) is distinct from the invariant mass of the
	selected charged tracks, and the two channels can have different
	acceptances at the same \(M\). This distinction will enter the
	experimental response in Sec.~\ref{sec:atlas-validation}.
	
	\subsection{Averaging over the instanton size}
	\label{sec:size-fold}
	
	Since both the mass insertion and the fermionic overlap depend on
	the instanton size, their relative contribution is determined by the
	integrals of the two weights rather than their ratio at a single
	radius. We use the maximally attractive valley of Ref.~\cite{KKS}
	with one-loop running for four active flavors. Introducing
	\(u=M\rho\), \(\xi=R/\rho\), and \(\ell=4\pi/\alpha_s(1/\rho)\),
	we write the exponent as
	\begin{equation}
		\begin{aligned}
			\Phi(M,\rho,\xi)
			&=u\xi-\ell\,{\cal S}(\xi)-\frac{u^2}{\ell}\ln u,\\
			\ell &=\frac{4\pi}{0.118}-\frac{50}{3}\ln(M_Z\rho).
		\end{aligned}
		\label{eq:valley-action}
	\end{equation}
	Here \({\cal S}\) is the dimensionless valley action of
	Ref.~\cite{KKS} and \(M_Z=91.1876\gev\). We solve the saddle
	equations in \(\rho\) and \(\xi\) at each \(M\). At a fixed
	radius we solve \(u=\ell{\cal S}'(\xi)\) on the branch with
	\({\cal S}''(\xi)<0\). We integrate this separation mode by
	steepest descent and keep the radial integral along the real
	axis. The dimensionless integration variable is
	\(q=\ln(\rho/\rho_\star)\), where \(\rho_\star\) is the saddle
	radius. The resulting weight is
	\begin{equation}
		w_M(q)=A_M(q)\,\omega^6(\xi(q))\,
		e^{\Phi(M,\rho,\xi(q))-\Phi_\star}.
		\label{eq:weight-size}
	\end{equation}
	The three light flavors account for the common factor \(\omega^6\).
	The collective-coordinate measure and the Gaussian integrals over
	the remaining modes enter through \(A_M\)
	(Appendix~\ref{app:implementation}). These weights refer to the
	leading valley with equal instanton and anti-instanton saddle sizes.
	
	We integrate each channel weight over \(q\), then divide the
	open-channel integral by their sum,
	\begin{equation}
		F_c^{\rm int}(M;K)=
		\frac{\displaystyle\int\dd q\,w_M(q)\,\omega^2 K}
		{\displaystyle\int\dd q\,w_M(q)
			\bigl[\omega^2 K+(\mc\rho)^2\bigr]} .
		\label{eq:size-average}
	\end{equation}
	For propagation, we use \(K_R(\mc\rho\xi(q))\) or
	\(K_{\rm zm}(\mc\rho,\xi(q))\) in this equation. For the
	on-shell cut, we use the Poisson average of \(K_{M,n}^{(\nu)}\)
	with the multiplicity distribution held fixed at each \(M\).
	The reference integral covers
	\(u\geq2\), \(\xi\geq1\), and \(\mc\rho\leq1\), the range
	where the active-charm mass insertion is used. For the cutoff checks we raise the lower separation cut to \(\xi=1.2\) or restrict \(m_c\rho\leq0.9\).
	
	The radial width is about \(0.10\) in \(\ln\rho\). Although
	Eq.~\eqref{eq:size-average} incorporates both fermionic weights in
	the radial integral, it still uses a common stationary separation.
	The overlap decreases with \(\xi\), and its different powers in the
	two weights can consequently shift the stationary point by different
	amounts.
	
	\subsection{Channel-dependent separation saddle}
	\label{sec:partonic-checks}
	
	To account for this effect, write \(B=\Phi_{\xi\xi}>0\) on the
	reference branch and \(P_M=A_M\sqrt B\), so that the Gaussian
	determinant of the separation mode is excluded from \(P_M\).
	For \(a=0,1\), define \(W_0=(m_c\rho)^2\omega^6\) and
	\(W_1=\omega^8K\). At each real radius we solve the nonlinear
	stationary equation for each channel,
	\begin{equation}
		L_a=\Phi+\ln W_a+\ln P_M,\qquad
		\partial_\xi L_a(M,\rho,\xi_a)=0,
		\label{eq:shifted-saddle}
	\end{equation}
	selecting the branch with \(\partial_\xi^2 L_a>0\).
	The separation contour is treated locally in the imaginary
	direction, giving the reduced integrals
	\begin{equation}
		I_a(M)=\int\dd q\,
		\frac{\exp[L_a(M,\rho,\xi_a)-\Phi_\star]}
		{\sqrt{\partial_\xi^2 L_a(M,\rho,\xi_a)}} .
		\label{eq:shifted-integral}
	\end{equation}
	The common Gaussian normalization cancels in the ratio
	\(F_c=I_1/(I_0+I_1)\). We retain the original radial domain and
	also examine the effect of keeping \(P_M\) outside the stationary
	exponent. The change in the exponent can be understood locally:
	at fixed radius, a perturbation \(g\,\delta\xi\) displaces the reference
	stationary point by \(-g/B\) and changes the exponent evaluated there
	by \(-g^2/(2B)\). The rate can therefore decrease even if the stationary
	separation increases. Appendix~\ref{app:implementation} relates this
	construction to the stationary points of the full two-variable exponent.
	
	\begin{figure}[t]
		\centering
		\includegraphics[width=\columnwidth]{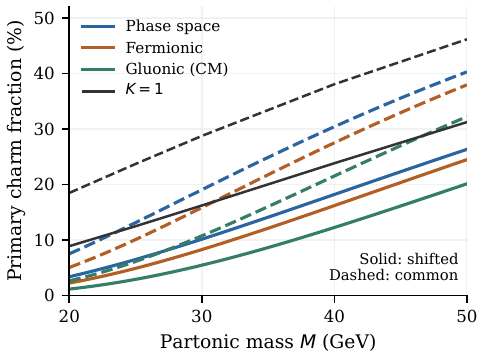}
		\caption{Primary charm fraction from the size integrals. Solid
			lines include the channel-dependent separation saddle, while dashed
			lines use the common separation. The three colors denote the
			recoil prescriptions used in the event simulation. The black
			curves retain the mass insertion with \(K=1\).}
		\label{fig:model-spread}
	\end{figure}
	
	The size integral at common separation gives \(18.48\%\) and \(46.14\%\)
	at \(M=20\) and \(50\gev\), respectively, for \(K=1\). Since
	its common measure is positive, it obeys
	\begin{equation}
		F_c^{\rm int}(M;K)\leq F_c^{\rm int}(M;1),\qquad 0\leq K\leq1 .
		\label{eq:charm-bound}
	\end{equation}
	For the energy-constrained kernels \(K\) depends on \(M\) but
	not on the geometry at fixed \(M\) with the reference multiplicity
	law. It therefore factors out of the shifted open integral as well.
	With the channel-dependent saddle, the \(K=1\) fraction falls to \(8.89\%\) at \(20\gev\)
	and \(31.22\%\) at \(50\gev\). With the five original finite-mass
	prescriptions, the ranges are \(1.13\)--\(4.09\%\) and
	\(19.97\)--\(26.32\%\), respectively, compared with
	\(2.58\)--\(11.53\%\) and \(32.02\)--\(41.96\%\) at the common
	separation. Figure~\ref{fig:model-spread} shows the on-shell
	prescriptions used for hadronization. Moving the gluon weight from
	the recoil frame to the total center of mass changes the shifted
	fractions by at most \(0.14\) percentage points at the five sampled
	masses. The choice of recoil weight has a substantially larger effect than
	the frame in which the gluon energies are evaluated.
	
	The channel-dependent separation is obtained here by local
	steepest descent in the reduced valley measure, without a global
	contour deformation. Both this prescription and the common separation are carried into the event simulation.
	While the local and finite-source kernels probe the geometry dependence,
	the exclusive event generation uses the on-shell cuts, for which the
	normalized momentum weights are known explicitly.
	
	\subsection{Charm mass and relative color orientation}
	\label{sec:mass-color}

	The mass enters the two branches in different places. We write
	\(m_{\rm ins}\) in the zero-mode insertion and \(m_{\rm kin}\) in the
	pair threshold and spin factor of Eq.~\eqref{eq:fixedm}. At each
	partonic mass we take all nine pairs from
	\(m_{\rm ins},m_{\rm kin}\in\{1.10,1.27,1.60\}\gev\).
	The radius cut is \(m_{\rm ins}\rho\leq1\). These effective-mass
	variations probe the model of the insertion and the on-shell cut.
	The \(2025\) PDG listing quotes
	\(\overline m_c(\overline m_c)=1.2730\pm0.0046\gev\)
	in the \(\overline{\rm MS}\) scheme \cite{PDG}. For a separate
	scale test we hold \(m_{\rm kin}=1.27\gev\) and run only the
	insertion at one loop with four active flavors \cite{Lu},
	\begin{equation}
		m_{\rm ins}(1/\rho)=m_0
		\left[\frac{\alpha_s(1/\rho)}{\alpha_s(m_0)}\right]^{12/25},
		\qquad m_0=1.27\gev .
		\label{eq:running-charm}
	\end{equation}
	Here \(\alpha_s\) is the coupling in Eq.~\eqref{eq:valley-action}.
	Varying the common effective mass over the much wider range above
	tests assumptions that an experimental mass error alone cannot cover.

	We next integrate the relative color orientation \(U\in SU(3)\).
	Following the projected overlap of Lu \cite{Lu} and the factorized
	bosonic interaction of Ref.~\cite{KMS}, let \(O\) be the upper
	\(2\times2\) block of \(U\) in the instanton embedding and define
	\begin{align}
		h&=\tfrac14|\Tr O|^2,\qquad
		f=\tfrac16\big[2|\Tr O|^2-\Tr(OO^\dagger)\big],
		\nonumber\\
		{\cal O}_j(X)&=\int \dd U\,h^j e^{-X(1-f)},\qquad
		X=\ell[1-{\cal S}(\xi)] .
		\label{eq:haar-charm}
	\end{align}
	The Haar measure has unit integral. In the factorized calculation
	the exact angular weight for this bosonic ansatz is \({\cal O}_0\)
	in each channel. In the projected calculation, each squared fermion
	overlap carries one power of \(h\). The three light pairs give
	\({\cal O}_3\) for the insertion channel, and the additional charm
	pair gives \({\cal O}_4\) for the open channel. We replace the last
	factor in Eq.~\eqref{eq:prefactors} by the corresponding
	\({\cal O}_j\) before the radial integral. For the shifted saddle we
	also include it in Eq.~\eqref{eq:shifted-saddle} before extremizing.
	All three angular treatments use the same emission kernel at fixed
	\(M\). This assumption isolates the projected overlap. Correlations
	of color with final-state momenta would require the interacting
	massive amplitude.

	\begin{table}[t]
		\caption{Primary-pair fraction in percent for the projected Haar
			overlap, common separation and phase-space recoil. \(M\) is
			the partonic mass. Both mass inputs are given in GeV. In the
			last row only the insertion runs according to
			Eq.~\eqref{eq:running-charm}.}
		\label{tab:mass-scan}
		\centering
		\begin{tabular}{ccrrr}
			\toprule
			\(m_{\rm ins}\) & \(m_{\rm kin}\) & \(M=20\) & \(35\) & \(50\)\\
			\midrule
			1.10 & 1.10 & 9.48 & 27.80 & 43.29\\
			1.10 & 1.27 & 7.73 & 25.91 & 41.92\\
			1.10 & 1.60 & 4.93 & 22.05 & 38.90\\
			1.27 & 1.10 & 7.27 & 22.41 & 36.42\\
			1.27 & 1.27 & 5.91 & 20.79 & 35.13\\
			1.27 & 1.60 & 3.74 & 17.51 & 32.33\\
			1.60 & 1.10 & 4.54 & 15.40 & 26.52\\
			1.60 & 1.27 & 3.67 & 14.19 & 25.44\\
			1.60 & 1.60 & 2.30 & 11.80 & 23.13\\
			\midrule
			Running & 1.27 & 6.45 & 25.26 & 43.36\\
			\bottomrule
		\end{tabular}
	\end{table}

	The two mass effects are easiest to distinguish at \(50\gev\).
	Across the full insertion scan at fixed \(m_{\rm kin}=1.27\gev\),
	the fraction falls from \(41.92\%\) to \(25.44\%\). Scanning the
	threshold alone at fixed \(m_{\rm ins}=1.27\gev\) changes it from
	\(36.42\%\) to \(32.33\%\) (Table~\ref{tab:mass-scan}). At
	\(20\gev\) the threshold variation accounts for a larger share of
	the change. For comparison, moving both inputs together across the
	quoted PDG interval changes the projected fraction by only \(0.15\)
	percentage points at \(20\gev\) and \(0.40\) at \(50\gev\) from
	one endpoint to the other. This last exercise measures the local
	slope of the chosen model.

	\begin{figure*}[t]
		\centering
		
		\begin{tikzpicture}
			\begin{axis}[
				charm axis,width=.49\textwidth,height=55mm,
				xmin=20,xmax=50,ymin=0,ymax=52,xtick={20,30,40,50},
				ytick={0,10,20,30,40,50}, xlabel={Partonic mass \(M\) (GeV)},
				ylabel={Primary-pair fraction (\%)},legend pos=north west,
				title={(a) Common separation},title style={font=\small}
			]
				\addplot[name path=clrlo,draw=none,forget plot] table[x=M,y=lower]{color_scan.dat};
				\addplot[name path=clrhi,draw=none,forget plot] table[x=M,y=upper]{color_scan.dat};
				\addplot[red!10,forget plot] fill between[of=clrlo and clrhi];
				\addplot[blue!65!black,thick,dashdotted] table[x=M,y=bos]{color_scan.dat};
				\addlegendentry{Factorized Haar}
				\addplot[red!65!black,thick] table[x=M,y=project]{color_scan.dat};
				\addlegendentry{Projected Haar}
				\addplot[red!65!black,thick,dashed] table[x=M,y=running]{color_scan.dat};
				\addlegendentry{Projected, running mass}
			\end{axis}
		\end{tikzpicture}\hfill
		\begin{tikzpicture}
			\begin{axis}[
				charm axis,width=.49\textwidth,height=55mm,
				xmin=20,xmax=50,ymin=0,ymax=52,xtick={20,30,40,50},
				ytick={0,10,20,30,40,50}, xlabel={Partonic mass \(M\) (GeV)},
				ylabel={Primary-pair fraction (\%)},legend pos=north west,
				title={(b) Channel-dependent separation},title style={font=\small}
			]
				\addplot[black!75,thick,dotted] table[x=M,y=shkks]{color_scan.dat};
				\addlegendentry{KKS}
				\addplot[blue!65!black,thick,dashdotted] table[x=M,y=shbos]{color_scan.dat};
				\addlegendentry{Factorized Haar}
				\addplot[red!65!black,thick] table[x=M,y=shpr]{color_scan.dat};
				\addlegendentry{Projected Haar}
			\end{axis}
		\end{tikzpicture}
		\caption{Mass and color dependence of the size-integrated primary-pair fraction for phase-space recoil.
			(a) The solid and dash-dotted lines use \(m_{\rm ins}=m_{\rm kin}=1.27\gev\).
			The shaded interval spans the projected results for equal fixed masses of 1.10 and \(1.60\gev\).
			The dashed curve runs the insertion mass with the threshold fixed.
			(b) Each channel chooses its own separation at \(m_{\rm ins}=m_{\rm kin}=1.27\gev\).
			Replacing the bosonic angular factor then also changes the stationary point.}
		\label{fig:color-scan}
	\end{figure*}
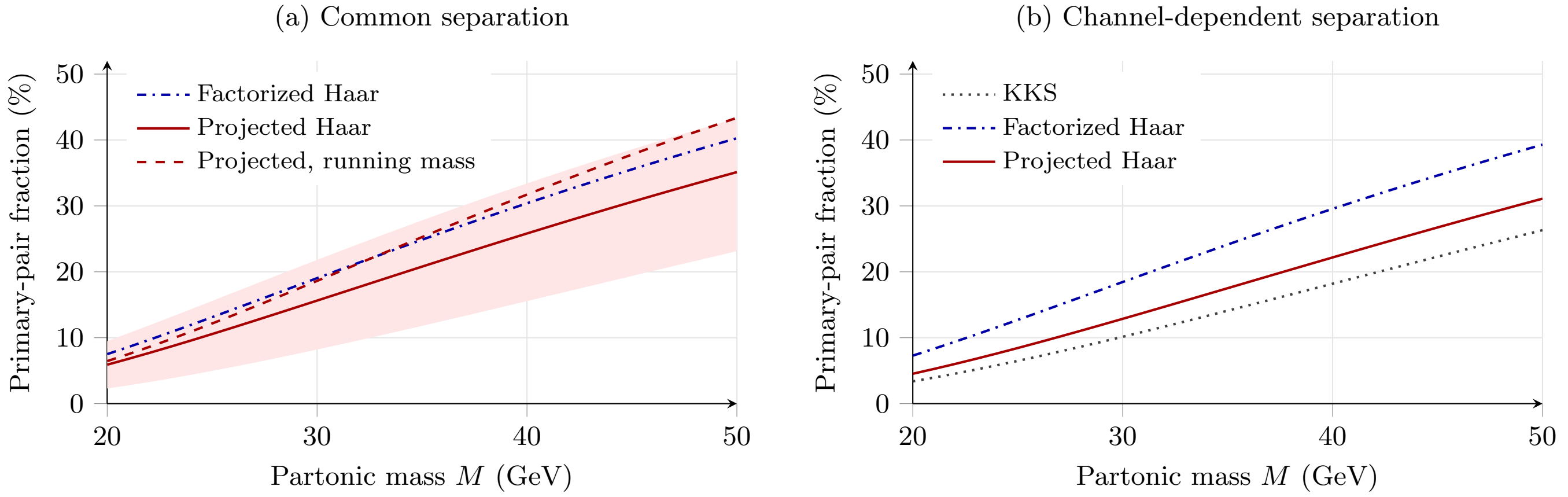

	At the common saddle, direct bosonic Haar averaging gives \(7.51\%\)
	and \(40.26\%\) at the two endpoints for the central fixed masses and
	phase-space recoil, within \(0.01\) percentage points of the KKS
	angular prescription. Keeping this Haar measure and turning on the
	fermionic projection gives \(5.91\%\) and \(35.13\%\).
	The corresponding projected values for fermion-weighted recoil are
	\(3.95\%\) and \(32.93\%\). One can also compare directly with
	Lu's leading weights by setting \(K=1\). With a running insertion and
	factorized Haar measure we obtain \(19.99\%\) and \(54.84\%\). The
	chiral cut with phase-space recoil reduces these to \(8.22\%\) and
	\(48.86\%\). Thus the statement that primary charm lies below one
	half depends on specifying both the mass prescription and the
	treatment of pair emission.

	The angular weight has a second effect once the separation is allowed
	to move. At \(50\gev\), the shifted KKS, factorized Haar and
	projected Haar prescriptions give \(26.32\%\), \(39.29\%\) and
	\(31.10\%\), respectively, with the central mass and the same cut
	[Fig.~\ref{fig:color-scan}(b)]. The projected overlap still lowers
	the fraction relative to the factorized Haar result. The difference
	between the two bosonic prescriptions is larger here because the
	stationary equation also depends on the derivative of their angular
	weight. Agreement between their fractions at the common saddle
	therefore gives little information about this displacement.

	\section{Prompt charm in simulation and in the ATLAS fit}
	\label{sec:prompt-charm}
	
	\subsection{Prompt-charm observable}
	
	After confinement, the charm content of the hard event can be probed
	through the production of charmed hadrons. We use the decay
	\(D^0\to K^-\pi^+\) and its charge conjugate, defining a tag as an
	event with at least one such prompt decay that satisfies the cuts
	below. Charm from beauty decays is excluded. We first identify the
	decays at particle level using their generated daughters, before
	formulating the reconstructed-candidate measurement in
	Sec.~\ref{sec:atlas-validation}.
	
	To compare the flavor composition of samples with similar charged-track
	kinematics, we use the scalar transverse momentum sum
	\(\st=\sum_i p_{T,i}\), the track multiplicity \(\ntrk\), and the
	charged-track invariant mass \(\mch\), computed by assigning each
	track the pion mass. Following ATLAS, the isotropy is characterized
	by \(D=27\lambda_1\lambda_2\lambda_3\), where the \(\lambda_i\) are
	the eigenvalues of the unit-trace quadratic track momentum tensor
	\cite{ATLAS}. We evaluate it in the laboratory frame and define the
	high-isotropy sample by \(D\geq0.30\). The inclusive selection and
	the tag definition are identical for the flavor hypotheses.
	
	\subsection{Signal spectrum and particle-level simulation}
	\label{sec:simulation}
	\label{sec:twochannel-spectrum}
	
	The relative population of the two channels at parton level does not
	by itself determine the charm-tag probability, since their acceptances
	can differ. We generate the channels independently and use the KKS
	partonic rate and gluon luminosity to define a reference mass spectrum
	(Appendix~\ref{app:mc}). With \(I_*\) the unshifted open integral
	for \(K=1\), define \(u_a=I_a/I_*\), evaluated consistently for
	each separation prescription. In the one-pair hypothesis, the reference
	mass spectrum is combined with the conditional open-channel momentum
	distribution. In the two-channel hypothesis, each branch enters with
	fraction \(u_a/(u_0+u_1)\). We consider both the original reference
	spectrum and the spectrum multiplied by \(u_0+u_1\), leaving the
	overall instanton rate free. The first choice isolates the effect of
	the flavor mixture; the second incorporates the relative mass dependence
	of the reduced integrals.
	
	We generate partonic systems in \(20\leq M\leq50\gev\) with
	massless light quarks, charm of mass \(1.27\gev\), and gluons drawn
	from the reference Poisson law. The mean is
	\(\lambda_g=5.5+1.3(M/\gev-20)/30\), with truncation at 30 gluons.
	We use RAMBO \cite{RAMBO} and its massive mapping to sample the
	momenta. The three recoil models apply the charm chiral spin factor
	alone (phase-space recoil), the additional three light-pair invariant
	weights (fermionic recoil), or these weights together with the
	squared gluon energies in the hard center of mass (gluonic recoil).
	Each normalized momentum distribution uses its own massive cut.
	In particular, at fixed \(M\) the open-branch gluon distribution is
	proportional to \(\mathcal P(n_g;\lambda_g) K_{M,6+n_g}\), with the
	appropriate recoil kernel. The conditional branch weights and the
	production fractions account for the mass suppression only once.
	
	The partons are connected into color-singlet strings with random
	quark--antiquark assignments and gluon insertions. PYTHIA 8.318
	\cite{Pythia8} evolves this central system with a timelike shower
	and hadronizes it using the A14 tune \cite{TuneA14}. The signal
	simulation contains no initial-state shower, multiparton interactions
	or beam remnants. The minimum-bias background simulations instead
	include the ordinary inelastic process generation, showers, beam
	remnants and multiparton interactions, with the A14 and Monash
	\cite{Monash} tunes at \(\sqrt{s}=13\,\mathrm{TeV}\).
	We use \(10^6\) and \(5\times10^5\) background events, respectively.
	
	In all samples we select charged final particles with \(p_T>0.5\gev\),
	\(|\eta|<2.5\), \(|d_0|<1.5\) mm and \(|z_0\sin\theta|<1.5\) mm,
	using straight trajectories from the production vertices. Events
	must have at least three tracks and \(10<\st<20\gev\). A tag requires
	a prompt \(D^0\) or \(\bar D^0\) with \(p_T>2\gev\) and \(|y|<2.1\),
	decaying in the right-sign \(K\pi\) mode with both daughters accepted
	as tracks. Beauty-hadron ancestry is vetoed. The physical branching
	fraction is restored by event weights, including in the inclusive
	denominator (Appendix~\ref{app:mc}).
	
	\subsection{Charm-tag probabilities at matched track kinematics}
	
	For each recoil model we compare the one-pair reference with four
	two-channel hypotheses, obtained by combining the two mass spectra
	and the two separation saddles. To compare all 15 hypotheses at
	similar track kinematics, a design sample of 100,000 signal proposals
	is used to determine a common high-isotropy support in
	\((\st,\ntrk,\mch)\). All three retained cells have
	\(12\leq\mch/\gev<20\). Two have \(10\leq\st/\gev<14\), with
	\(9\leq\ntrk<12\) and \(12\leq\ntrk<15\), respectively; the third
	has \(14\leq\st/\gev<18\) and \(12\leq\ntrk<15\).
	Normalizing the minimum inclusive cell probabilities across hypotheses
	gives the common target probabilities \(g_j=0.4655, 0.4686, 0.0659\)
	in this order. Within each cell, a regularized exponential tilt
	adjusts the distributions of the three rescaled linear kinematic
	variables. Its coefficients are determined from the inclusive
	distributions of the design sample alone.
	
	For hypothesis \(h\) let \(w_i^{(h)}\) be the physical event weight
	and \(\boldsymbol f_j\) the rescaled kinematic vector. The matched
	tag probability is
	\begin{equation}
		t_h=\sum_j g_j\frac{\sum_{i\in j}w_i^{(h)}
			e^{\boldsymbol\theta_{hj}\cdot\boldsymbol f_j(\mathbf x_i)}T_i}
		{\sum_{i\in j}w_i^{(h)}
			e^{\boldsymbol\theta_{hj}\cdot\boldsymbol f_j(\mathbf x_i)}} ,
		\label{eq:matched-mc}
	\end{equation}
	where \(T_i\) is the event tag indicator. To test the matching on
	independent events, the support, target
	probabilities and tilt coefficients are fixed before generating a
	validation sample of 400,000 new signal proposals in two cohorts of
	200,000. The second cohort allocates more proposals to poorly
	sampled strata; the cohorts enter with equal exposure after
	independent stratum normalization. In the combined validation sample,
	399,846 proposals yield valid events. The 47,605 high-isotropy events
	include 26,294 events in the common support, which covers
	57.8--63.1\% of the weighted high-isotropy population. The maximum
	pairwise standardized mean difference across the three variables
	and all hypotheses is 0.170, compared with 0.346 before matching.
	The minimum effective inclusive sample size is 352.1, and the
	minimum across all cell--hypothesis pairs is 56.6. The maximum
	marginal cumulative-distribution distance is 0.115. The standardized
	mean difference meets the design criterion of 0.25
	in 94.85\% of the block-bootstrap resamples. Further balance diagnostics and the uncertainty analysis are given in Appendix~\ref{app:validation}.
	
	\begin{table*}[t]
		\centering
		\caption{Particle-level prompt \(D^0\to K\pi\) tag probabilities
			\(t_h\) (in percent) and suppression ratios \(Q=t_{\rm one}/t_{\rm two}\)
			at high isotropy on the common support of the independent
			400,000-proposal sample. The reference two-channel calculation
			retains the KKS mass spectrum and common separation saddle; the
			second calculation uses the modified spectrum and channel-dependent
			separation saddle. Errors are paired block-bootstrap standard errors.}
		\label{tab:spectrum-tags}
		\begin{tabular}{lccccc}
			\toprule
			& & \multicolumn{2}{c}{Fixed spectrum, common saddle} & \multicolumn{2}{c}{Modified spectrum, shifted saddle} \\
			\cmidrule(lr){3-4}\cmidrule(lr){5-6}
			Recoil prescription & One-pair tag (\%) & Two-channel tag (\%) & \(Q\) & Two-channel tag (\%) & \(Q\) \\
			\midrule
			Phase space & \(2.266\pm0.214\) & \(0.3286\pm0.0203\) & \(6.90\pm0.39\) & \(0.1642\pm0.0103\) & \(13.80\pm0.78\) \\
			Fermionic & \(2.137\pm0.259\) & \(0.2377\pm0.0260\) & \(8.99\pm0.63\) & \(0.1158\pm0.0130\) & \(18.45\pm1.40\) \\
			Gluonic (hard CM) & \(1.746\pm0.151\) & \(0.1290\pm0.0119\) & \(13.54\pm0.89\) & \(0.0612\pm0.0057\) & \(28.52\pm1.86\) \\
			\bottomrule
		\end{tabular}
	\end{table*}
	
\begin{figure}[t]
		\centering
		\includegraphics[width=\columnwidth]{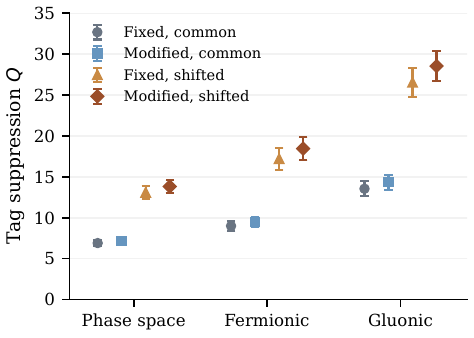}
		\caption{Ratio of the one-pair and two-channel prompt-tag probabilities
			on the independent matched high-isotropy sample for the four
			combinations of mass spectrum and separation prescription. Error bars
			are correlated Monte Carlo statistical errors.}
		\label{fig:atlas-controls}
	\end{figure}

	The suppression of primary charm remains visible in the prompt-tag
	probabilities after fragmentation and track selection
	(Table~\ref{tab:spectrum-tags}). At fixed spectrum and common saddle,
	phase-space recoil gives a reduction by \(6.90\pm0.39\), which
	becomes larger when the momentum dependence of the light-pair and
	gluon weights is included. Figure~\ref{fig:atlas-controls} shows that
	changing the separation saddle has a greater effect than modifying the
	mass spectrum; together these changes give suppression factors of
	about 14--29. Repeating Eq.~\eqref{eq:matched-mc} with zero tilt
	coefficients yields \(6.89\pm0.38\), \(9.07\pm0.67\), and
	\(13.36\pm0.88\) for the fixed-spectrum, common-saddle calculation.
	The close agreement between cell-only and continuous matching indicates
	that the depletion is not primarily driven by residual differences
	in the three track observables.
	
	Showering can produce charm even in the absence of a primary pair.
	Among 220,000 light-branch proposals, 97 tagged events pass the
	inclusive selection and 19 lie on the matched support. For the three
	recoil models, the light branch contributes 0.42\%, 0.89\% and 0.56\% of
	the tagged weight at fixed spectrum and common saddle, increasing to
	0.73\%, 1.58\% and 0.96\% with the shifted saddle and modified spectrum.
	We retain this contribution in all tag probabilities, although the
	small effective number of secondary-charm tags (1.6--5.5) limits the
	precision with which it can be determined.
	
	\subsection{Propagation of mass and color variations to the tag}
	\label{sec:tag-color}

	An angular change in the hard fraction need not give the same
	relative change in the tag rate. The two channels have different
	probabilities of entering a given cell, and either shower can
	produce charm. To test the propagation directly, we reweight a
	separate PYTHIA sample with 600,000 proposals per branch, generated
	with \(m_{\rm kin}=1.27\gev\). Its records carry the differential
	phase-space and fermionic recoil weights. We keep the KKS mass
	spectrum and the three target cell probabilities \(g_j\), and use
	cell means without the within-cell tilt. This sample gives its own
	one-pair reference of \((2.622\pm0.109)\%\) for phase-space recoil
	and \((2.053\pm0.140)\%\) for fermionic recoil. We compare
	variations on the same events within this sample. The main
	validation results in Table~\ref{tab:spectrum-tags} use their own
	event generation and matching.

	\begin{table}[t]
		\centering
		\caption{Two-channel prompt \(D^0\) tag probabilities in percent
			on the separate, cell-matched sample. The spectrum and kinematic
			mass are fixed. Parentheses give Monte Carlo standard errors in
			the last digits. Unless specified, the insertion mass is
			\(1.27\gev\).}
		\label{tab:orientation-tags}
		\begin{tabular}{lcc}
			\toprule
			Angular prescription & Phase space & Fermionic\\
			\midrule
			\multicolumn{3}{l}{Common separation}\\
			KKS & 0.406(12) & 0.269(15)\\
			Factorized Haar & 0.406(12) & 0.269(15)\\
			Projected, \(1.10\gev\) & 0.421(12) & 0.280(15)\\
			Projected, \(1.27\gev\) & 0.333(10) & 0.220(12)\\
			Projected, \(1.60\gev\) & 0.224(7) & 0.148(8)\\
			Projected, running & 0.390(11) & 0.260(14)\\
			\midrule
			\multicolumn{3}{l}{Channel-dependent separation}\\
			KKS & 0.216(6) & 0.143(8)\\
			Factorized Haar & 0.394(12) & 0.261(14)\\
			Projected & 0.274(8) & 0.181(10)\\
			\bottomrule
		\end{tabular}
	\end{table}

	At the common saddle the projected overlap lowers the two-channel tag
	probability by about \(18\%\) for either recoil at the central fixed
	mass. Running the insertion partly compensates this loss
	(Table~\ref{tab:orientation-tags}). With phase-space recoil, the
	one-pair to two-channel ratio on these same events changes from
	\(6.46\pm0.16\) to \(7.87\pm0.20\) when the KKS angular factor is
	replaced by the projected Haar average. With a shifted saddle the
	corresponding change is from \(12.11\pm0.34\) to \(9.58\pm0.26\).
	This reversal relative to KKS is already present in the partonic
	comparison of Fig.~\ref{fig:color-scan}. The event-level reweighting
	varies the production weights at fixed branch kinematics. Changing
	the kinematic charm mass would require regenerating the final
	momenta, shower and decays.

	\subsection{Background and reconstruction}
	
	For the A14 and Monash background samples, the inclusive
	particle-level tag probabilities are \((0.1049\pm0.0035)\%\) and
	\((0.1188\pm0.0052)\%\); restricting to high isotropy gives
	\((0.1602\pm0.0235)\%\) and \((0.1960\pm0.0245)\%\).
	These averages are over different track distributions from the
	matched signal. A common reweighting of signal and background does
	not give stable kinematic balance in held-out production blocks.
	The likelihood below consequently treats the background tag
	probabilities as quantities to be measured in data.
	
	We next examine the effect of daughter reconstruction on the
	particle-level suppression ratios. For each accepted candidate,
	we multiply the two daughter efficiencies and combine the candidate
	responses to obtain the probability of at least one reconstructed
	tag. We consider uniform efficiencies of 0.9 and 0.8 and the
	illustrative kinematic-dependent response in Appendix~\ref{app:reconstruction}. In the latter case the reference suppression factors in
	Table~\ref{tab:spectrum-tags} become 6.87, 8.92 and 13.47
	(13.75, 18.32 and 28.42 with the shifted saddle and modified spectrum).
	The relative depletion is thus stable under these variations of the
	accepted-candidate response. A detector-level calculation would also
	need to propagate track migrations through the inclusive selection
	and account for mass resolution and random \(K\pi\) combinations.
	
	\subsection{Including the charm tag in the ATLAS likelihood}
	\label{sec:atlas-validation}
	
	A joint measurement of inclusive and charm-tagged yields can exploit
	the different dependence of these observables on the signal normalization
	and flavor composition. ATLAS extracts the inclusive yield using an
	ABCD background estimate based on two classifier outputs \(X,Y\)
	(ABCDisCo). Cuts on these outputs define four regions, with the
	auxiliary regions constraining the background in region A. The fit
	uses signal and control bins in region A; the sphericity \(D\)
	distribution in the signal region provides a post-fit check
	\cite{ATLAS}. To extend this analysis to charm, the tag probabilities
	must be determined for the individual \((X,Y)\) bins, rather than
	identified with the rates on the common particle-level support.
	
	With the inclusive selection and classifier fixed, each bin
	\(k=(i,j)\) in the signal or control region supplies two counts.
	The first is the inclusive count \(N_k\). The second, \(n_k\),
	counts the subset containing a reconstructed \(D^0\) candidate
	that passes the mass-window and promptness cuts. Let \(B_k\) be
	the expected background yield and \(b_k\) the probability for a
	background event in that bin to carry the tag. Under signal
	hypothesis \(h\), denote the inclusive and tagged yields at unit
	signal strength by \(S_{kh}\) and \(S^{\rm tag}_{kh}\).
	The predicted total yield and event tag probability are then
	\begin{equation}
		\begin{aligned}
			\lambda_{kh}&=B_k+\mu S_{kh},\\
			p_{kh}&=\frac{B_k b_k+\mu S^{\rm tag}_{kh}}{\lambda_{kh}} .
		\end{aligned}
		\label{eq:atlas-tag-bin}
	\end{equation}
	The two counts contribute to the bin likelihood as
	\begin{equation}
		{\cal L}_{kh} =
		\operatorname{Pois}(N_k\mid\lambda_{kh})\,
		\operatorname{Binom}(n_k\mid N_k,p_{kh}) .
		\label{eq:atlas-tag-likelihood}
	\end{equation}
	Summing over \(n_k\) recovers the inclusive Poisson likelihood,
	and the conditional binomial factor incorporates the charm
	information from the same events. The full likelihood is the product
	over bins and auxiliary constraints on the parameters describing
	signal and background uncertainties. Both factors refer to integer
	event counts before closure weighting or sideband subtraction, with
	the Poisson mean expressed in the same convention. A common closure
	weight cancels in the ratio defining \(p_{kh}\). Weighting the data
	would also change their sampling variance. An implementation should
	use raw mutually exclusive counts with closure in the model, or retain
	the statistical covariance of the actual weighted fit \cite{ATLAS}.
	
	To compare the one-pair hypothesis with the two-channel
	calculation, let \(a=1\) label pair emission and \(a=0\)
	the mass insertion. The fraction \(\pi_{1h}(M)\) is unity
	for the one-pair hypothesis and \(F_c^{\rm int}(M)\) for
	the two-channel hypothesis, with \(\pi_{0h}=1-\pi_{1h}\).
	Write \({\cal A}_{ka}^{h}\) for the probability to enter the
	reconstructed inclusive bin and \({\cal T}_{ka}^{h}\) for the
	probability to enter that bin and pass the tag. The two signal
	templates follow from
	\begin{equation}
		\begin{pmatrix} S_{kh}\\ S^{\rm tag}_{kh}\end{pmatrix}
		= {\cal L}_{\rm int}\int\dd M\,
		\frac{\dd\sigma_{I,h}}{\dd M}
		\sum_{a=0}^{1}\pi_{ah}(M)
		\begin{pmatrix}{\cal A}_{ka}^{h}(M)\\{\cal T}_{ka}^{h}(M)\end{pmatrix},
		\label{eq:response}
	\end{equation}
	where \({\cal L}_{\rm int}\) is the integrated luminosity. Each
	hypothesis has its own mass spectrum and can have different
	momentum distributions within a branch. In each fit, one signal
	strength \(\mu\) applies across all bins. The tagged response
	includes reconstruction of the decay daughters and any additional
	charm from the shower or the underlying event in either channel.
	If a tag is defined by a candidate in a finite mass window, the
	signal and background templates must also include random pairs and
	nonprompt leakage. Alternatively, the candidate mass and displacement
	can enter the likelihood directly, with one event category per event.
	
	ATLAS reports a signal acceptance times efficiency of \(7.4\%\) for
	\(10<\st<20\gev\). Within that interval the unweighted signal-region
	acceptance is \(15\%\), or \(6.1\%\) after closure weighting
	\cite{ATLAS}. These efficiencies include the experimental response.
	The fiducial acceptances in our simulations refer to particle-level events before classification.
	
	The auxiliary ABCD regions can constrain the background charm
	rate. Let \(B_i,C_j,D_{\rm ABCD}\) be their inclusive background
	yields. The inclusive ABCD estimate in bin \(k\) is
	\(B_iC_j/D_{\rm ABCD}\) before the closure correction \cite{ATLAS}.
	Multiplying each auxiliary yield by its own tag probability
	\(b_i^{\rm B},b_j^{\rm C},b^{\rm D}\) gives the tagged estimate.
	Dividing the tagged estimate by the inclusive one and restoring
	the two closure corrections gives
	\begin{equation}
		b_k = \frac{\kappa_k^{\rm tag}}{\kappa_k^{\rm inc}}\,
		\frac{b_i^{\rm B} b_j^{\rm C}}{b^{\rm D}} ,
		\label{eq:tagged-abcd}
	\end{equation}
	where the \(\kappa_k\) correct the respective ABCD predictions
	for non-closure. In this raw-count convention \(\kappa\) multiplies the
	ABCD estimate, the inverse of the MC ABCD-to-direct weight used on the
	plane by ATLAS. Selecting charm can change the correlation
	between \(X\) and \(Y\), so the tagged sample needs its own
	closure check. The auxiliary regions can enter through their
	tag counts conditional on the inclusive counts, allowing for
	signal leakage where relevant. The \(K\pi\) mass sidebands
	constrain random pairs, while the candidate displacement helps
	separate \(D^0\) mesons from beauty decays \cite{LHCb,ATLASWcharm}.
	Using the same reconstruction and tag definition in the control
	and validation bins then tests the transfer of genuine prompt charm.
	
	The inclusive yields set the scale of the precision required for the
	background charm measurement. At fixed yields, a change
	\(\Delta t_{kh}\) in the signal tag probability
	\(t_{kh}=S^{\rm tag}_{kh}/S_{kh}\) changes the expected tag count by
	the same amount as a background variation
	\(\Delta b_k=(\mu S_{kh}/B_k)\Delta t_{kh}\). An independent
	constraint on \(b_k\) is therefore essential to distinguish a change
	in signal flavor composition from a change in background charm.
	
	\subsection{Conditional discrimination of the flavor hypotheses}
	\label{sec:direct-test}
	
\begin{figure}[t]
		\centering
		\includegraphics[width=\columnwidth]{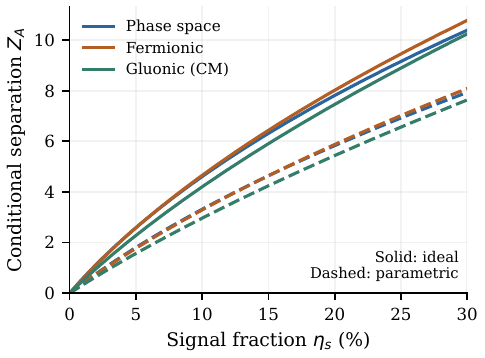}
		\caption{Illustrative Asimov separation of the one-pair and two-channel
			hypotheses for \(10^4\) selected events, as a function of an assumed
			signal fraction, using the fixed-spectrum, common-saddle calculation. The background tag probability is fixed to \(10^{-3}\).
			Solid curves use ideal particle-level tags and dashed curves the
			kinematic daughter response. The curves do not include the uncertainty of a fitted background
			response.}
		\label{fig:tags}
	\end{figure}

	To illustrate how the tag information enters the fit, consider a
	sample of \(N\) selected events with a known signal fraction \(\eta_s\)
	and a calibrated background tag probability \(b\). The conditional
	probability under hypothesis \(h\) is
	\(p_h=(1-\eta_s)b+\eta_s t_h\). For the one-pair hypothesis as the
	data-generating model, the Asimov log-likelihood separation from the
	two-channel hypothesis is
	\begin{equation}
		Z_A^2=2N\left[p_1\ln\frac{p_1}{p_2}
		+(1-p_1)\ln\frac{1-p_1}{1-p_2}\right].
		\label{eq:asimov}
	\end{equation}
	Equation~\eqref{eq:asimov} is the fixed-probability Asimov
	log-likelihood-ratio statistic expressed as a square-root separation
	\cite{Cowan}; a frequentist significance for the nonnested hypotheses
	would require calibration. Figure~\ref{fig:tags} shows this quantity
	for a hypothetical sample of \(N=10^4\) events on the matched support,
	with \(b=10^{-3}\) and the fixed-spectrum, common-saddle signal rates
	in Table~\ref{tab:spectrum-tags}. We also show the result with the
	kinematic daughter-efficiency response, taking the background rate to
	be known after the same tag selection in each scenario. In a fit to
	the classifier bins, Eq.~\eqref{eq:atlas-tag-likelihood} and the
	auxiliary tagged counts would constrain the background, signal
	fractions and responses jointly.
	
	\subsubsection{What the published signal-region yield implies}
	\label{sec:atlas-scale}

	The inclusive fit gives \(S_0\simeq3.94\times10^3\) and
	\(B_0\simeq2.88\times10^4\) in the signal region, with
	\(32\,789\) entries reported in data \cite{ATLAS}. The nominal
	fitted signal fraction is \(\eta_0=S_0/(S_0+B_0)\simeq0.1204\).
	The three cells used to match the simulated signal cover
	\(57.8\)--\(63.1\%\) of its high-\(D\) population before the
	ATLAS classifier. Applying these percentages to \(S_0\) would
	require the joint response in Eq.~\eqref{eq:response}.
	In particular, the ATLAS yield and plotted distributions use the
	published closure convention. Their normalization sets a scale for
	the following calculation. The binomial sample size must count
	distinct, unweighted events.

	For a transparent estimate, let \(c_S\) and \(c_B\) denote the
	fractions of the fitted signal and background retained in a
	hypothetical charm analysis, and let \(\epsilon\) be the probability
	of retaining a true particle-level signal tag. Suppose that the
	retained signal has the tag rates of Table~\ref{tab:spectrum-tags},
	that \(c_S\) and \(\epsilon\) are common to the two hypotheses,
	and that tag migrations and false candidates in signal events are negligible. At fixed inclusive
	normalization the signal-tag contrast and the retained signal
	fraction would be
	\begin{align}
		\Delta n_s &= c_S\epsilon S_0(t_1-t_2),\nonumber\\
		\eta &= \frac{c_SS_0}{c_SS_0+c_BB_0}.
		\label{eq:tag-yield-scale}
	\end{align}
	For phase-space recoil the central tag contrast is \(76.4\,c_S\epsilon\)
	events. The analogous coefficients are \(74.9\) and \(63.7\) for the
	fermionic and gluonic recoils. With \(c_S=1/4\) and \(\epsilon=0.64\),
	these amount to about 12, 12 and 10 fewer signal tags. If the two
	flavor hypotheses migrate differently, each needs its own
	\(S_{kh}\) and \(S^{\rm tag}_{kh}\) in Eq.~\eqref{eq:atlas-tag-bin}.
	The quoted ATLAS selection efficiencies are already incorporated in
	the inclusive yield scale.

	The published classifier shape gives a more specific target. ATLAS
	defines its signal region by a predicted \(S/B>4\%\) and its control
	region by \(S/B<0.2\%\) before fitting \cite{ATLAS}. We digitize the
	two stacked vector histograms in the six signal-region bins of
	Fig.~4 of the first arXiv version, using the white component for
	background and the excess of the stack over it for signal. A second
	extraction from the ratio panel reproduces \(S_k/B_k\) to within
	\(1.5\times10^{-4}\). The digitized integrals differ from the
	quoted inclusive fit by \(-0.65\%\) for signal and \(+1.9\%\)
	for background. We therefore use only the two shapes and normalize
	them separately to \(S_0\) and \(B_0\), giving
	\(\widehat S_k,\widehat B_k\) in Table~\ref{tab:sr-shape}.

	\begin{table}[t]
		\centering
		\caption{Inclusive signal-region shapes from ATLAS Fig.~4
			\cite{ATLAS}, normalized to the reported fit. The bin label is
			the left edge on the unrolled classifier axis.
			The last column gives \(\widehat S_k(t_1-t_2)\) for phase-space
			recoil, assuming the same particle-level tag rates in each bin.
			It must be multiplied by the applicable coverage and retention.}
		\label{tab:sr-shape}
		\begin{tabular}{rrrrr}
			\toprule
			Bin & \(\widehat S_k\) & \(\widehat B_k\) & \(\eta_k\) (\%) & Tag contrast\\
			\midrule
			58 & 327 & 2456  & 11.7 & 6.34\\
			59 & 1741 & 14816 & 10.5 & 33.72\\
			60 & 281 & 952   & 22.8 & 5.45\\
			61 & 773 & 6972  & 10.0 & 14.97\\
			62 & 720 & 3356  & 17.7 & 13.94\\
			63 & 100 & 234   & 30.0 & 1.94\\
			\bottomrule
		\end{tabular}
	\end{table}

	The bin starting at 59 carries \(44\%\) of the signal-tag contrast
	under this transfer assumption, even though its signal purity is
	only \(10.5\%\). The bin starting at 63 has the highest purity,
	about \(30\%\), and contributes only \(2.5\%\) of the contrast.
	A measurement benefits from retaining both kinds of bin. Its
	statistical weight also depends on the number of background tags.

	We next ask how well two tag probabilities could be separated in a
	sample of this size. We evaluate the expected log likelihood ratio
	in both directions, generating the expected counts first with one
	hypothesis and then with the other, following the two-direction
	criterion of Lu \cite{Lu}. Let \(Z_{\min}\) be the smaller square
	root of the two expected deviances. For the finite-control example
	we let \(b_C\) be the tag probability in a signal-free background
	control sample and parameterize the transfer by
	\(\logit b=\logit b_C+\delta\). For trial signal fraction
	\(\eta'\) and alternative hypothesis \(a\), set
	\(p_a=(1-\eta')b+\eta'\epsilon t_a\).
	Writing \(D_{\rm B}\) for the Bernoulli divergence in
	Eq.~\eqref{eq:asimov}, the expected profiled deviance is
	\begin{equation}
		\begin{aligned}
		q_{h\to a}=\min_{b_C,\delta,\eta'}\ \bigg\{&
			2N D_{\rm B}(p_h^0\Vert p_a)
			+2N_C D_{\rm B}(b_0\Vert b_C)\\
			&+\frac{\delta^2}{\sigma_\delta^2}
			+\frac{(\eta'-\eta_0)^2}{\sigma_\eta^2}\bigg\}.
		\end{aligned}
		\label{eq:profile-tag}
	\end{equation}
	Here \(p_h^0=(1-\eta_0)b_0+\eta_0\epsilon t_h\) and
	\(Z_{\min}=\sqrt{\min(q_{1\to2},q_{2\to1})}\).
	The two Gaussian constraints represent independent auxiliary
	information in this counting example. A measurement would obtain
	the signal fractions and their correlations from the joint
	classifier fit.

	\begin{table}[t]
		\centering
		\caption{Conditional one-bin discrimination using the central
			signal probabilities of Table~\ref{tab:spectrum-tags} at fixed
			spectrum and common saddle. Each entry is \(Z_{\min}\) for an
			assumed unweighted exposure and response. Columns are defined
			in the text.}
		\label{tab:atlas-reach}
		\begin{tabular}{lccc}
			\toprule
			Recoil & Unit retention & Subset & Profiled subset\\
			\midrule
			Phase space & 7.42 & 2.65 & 2.07\\
			Fermionic   & 7.43 & 2.65 & 2.09\\
			Gluonic     & 6.70 & 2.36 & 1.88\\
			\bottomrule
		\end{tabular}
	\end{table}

	Table~\ref{tab:atlas-reach} uses an assumed reconstructed background
	tag probability \(b_0=0.0016\) in all three columns. Its magnitude is
	suggested by the unmatched high-isotropy A14 sample. The first
	column stipulates \(N=32\,789\) independent events, unit signal-tag
	retention, and known \(b_0,\eta_0\). The second has \(N=8197\),
	\(\epsilon=0.64\), and the same signal fraction, corresponding to
	equal signal and background coverage. The background rate is specified
	after selection in each case. The third uses the same subset and
	profiles Eq.~\eqref{eq:profile-tag} with \(N_C=30\,000\),
	\(\sigma_\delta=0.20\) in log odds, and \(\sigma_\eta=0.03\) in
	absolute signal fraction. This control sample would contain 48 tags
	on average. At \(c_S=c_B\) a background-probability change of
	\(0.170\), \(0.166\) or \(0.142\) percentage points would mimic the
	full signal-tag contrast at \(\epsilon=0.64\) for the respective
	recoils and fixed signal fraction. In the profiled example the
	control count alone measures \(b_C\) with a standard error of
	\(0.023\) percentage points. All columns hold the simulated signal
	tag rates fixed.

	We repeat the profiled subset calculation with the six reconstructed
	classifier-bin shapes in Table~\ref{tab:sr-shape}. We allocate
	the stipulated \(N\) trials in proportion to
	\(\widehat S_k+\widehat B_k\) and use
	\(\eta_k=\widehat S_k/(\widehat S_k+\widehat B_k)\) in the expected
	counts. In the alternate fit a common signal rescaling multiplies all
	bin odds \(\eta_k/(1-\eta_k)\) by the same factor. The corresponding inclusive
	fraction \(\eta'\) carries the constraint of
	Eq.~\eqref{eq:profile-tag}. The assumed \(b,\delta,\epsilon\) and
	signal tag probabilities are shared across bins. Summing the six
	binomial deviances and applying the auxiliary constraints once gives
	\(Z_{\min}=2.13,\,2.15,\,1.98\) for the phase-space, fermionic and
	gluonic recoils. These values use the published post-fit shapes and
	assumed tag transfers. Bin-dependent background closure and measured
	\(D^0\) efficiencies would enter through Eq.~\eqref{eq:atlas-tag-bin}.

	For gluonic recoil the reference signal-tag ratio is the largest of
	the three, yet it gives the weakest separation in this example. Its
	one-pair tag is rarer, so fewer tags distinguish the hypotheses.
	With \(\epsilon=0.64\) and perfectly known \(b_0,\eta_0\), between
	\(1.05\times10^4\) and \(1.33\times10^4\) independent events would
	be needed for \(Z_{\min}=3\) across the three recoils. The published
	event-shape result supplies neither the reconstructed prompt-tag counts
	nor the flavor-dependent response in the classifier bins. An observed
	flavor significance, or a calibrated expected ATLAS sensitivity,
	requires those inputs and the tagged control-to-signal transfer.

	\section{Conclusions}
	\label{sec:conclusions}

	The mass of the charm quark plays two distinct roles in an
instanton transition. It sets the minimum invariant mass required
to produce a \(c\bar c\) pair. It also allows the charm zero mode
to be saturated without producing such a pair. We have calculated
how this second possibility affects the number of events in which
a \(D^0\) meson or its antiparticle decays into a kaon and a pion.

We first assumed, as in the ATLAS signal simulation, that every
instanton transition produces a primary charm pair. In our
reference calculation, \((2.27\pm0.21)\%\) of the selected signal
events then contain at least one \(D^0\to K^-\pi^+\) decay or its
charge conjugate. When we allow both processes, the fraction falls
to \((0.329\pm0.020)\%\). These predictions refer to events selected
at particle level. The uncertainties reflect the finite size of
the simulated samples.

The difference persists when we compare events with very similar
charged-track distributions. A charm pair can also form during
the parton shower. In our reference simulation, however, less
than \(1\%\) of the signal events containing an accepted \(D^0\)
decay come from transitions without a primary charm pair. The
small number of such events limits the precision of this estimate.

We have examined how much these results depend on the way the
light quarks and gluons share the available energy. For the KKS
mass spectrum and a common saddle point for the separation between
the instanton and anti-instanton, the three recoil prescriptions
give reductions by factors ranging from about seven to fourteen.
When we determine the separation separately for each process and
also modify the mass spectrum, these factors range from about
fourteen to twenty-nine (Table~\ref{tab:spectrum-tags}).

In a separate sample at \(m_c=1.27\gev\), we have also studied
how the relative color orientation of the instanton and
anti-instanton affects the prediction when both processes are
allowed. At the common saddle point, including the color dependence
of the overlap between the fermion zero modes lowers the predicted
fraction by about \(18\%\) relative to the KKS prescription for
both recoil models examined in this sample
(Table~\ref{tab:orientation-tags}).

The distribution of events published by ATLAS illustrates the
importance of measuring charm production in the background.
Suppose that the predicted fractions apply in all six bins of
the signal region, that we retain the same proportion of signal
events in each bin, and that the decay reconstruction efficiency
is uniform. The bin labeled 59 then accounts for \(44\%\)
of the predicted difference in the number of signal events
containing a \(D^0\) decay. Yet the ATLAS fit attributes only
\(10.5\%\) of the events in that bin to signal
(Table~\ref{tab:sr-shape}).

We therefore propose measuring the fraction of events containing
the same decays in the ATLAS control regions. This would help
determine how many of the events containing a \(D^0\) in the
signal region can be attributed to ordinary hadronic collisions.
To establish how well ATLAS could distinguish the two descriptions,
one would need to know how accurately this background can be
estimated and how efficiently the decay can be reconstructed
in each bin.

A small yield of \(D^0\) mesons in the excess would be compatible
with an instanton origin. The measurement we propose would allow
ATLAS to test the more specific assumption that every instanton
transition produces a primary charm pair.

	\section*{ACKNOWLEDGMENTS}
	A. C. and G. P. acknowledge partial financial support from MIUR.
	The authors acknowledge support from the Istituto Nazionale di Fisica
	Nucleare (INFN) through the Iniziativa Specifica QGSKY.
	
	\section*{Data availability}
	The accompanying numerical material contains the mass and color grids,
	the event weights and tag indicators used for Table~\ref{tab:orientation-tags},
	and the code for the conditional counting examples in
	Table~\ref{tab:atlas-reach}. The full Monte Carlo records, generation
	configurations and analysis codes are available from the authors upon
	reasonable request.
	\appendix
	\section{Semiclassical integrals and recoil normalization}
	\label{app:implementation}
	\subsection{Valley integration}
	
	For the valley integral, write \(B=\ell(-{\cal S}'')\)
	on the chosen branch. The radial curvature is
	\(\sigma_q^{-2}=-\Phi_{qq}+\Phi_{q\xi}^2/\Phi_{\xi\xi}\)
	at the saddle, with \(\Phi_{\xi\xi}=B\). In the
	coordinate \(a=\tfrac12\ln(\rho_I/\rho_{\bar I})\)
	at fixed geometric mean \(\rho=\sqrt{\rho_I\rho_{\bar I}}\),
	the valley and radiation exponent contributes
	\(-C_a a^2\), with
	\(C_a=2u/\xi+2u^2\ln(u)/\ell\).
	The three spatial components of the separation give a factor
	proportional to \(\rho^3(\xi/u)^{3/2}\). Our reference angular prefactor is the Gaussian
	orientation integral of Ref.~\cite{KKS}. Up to a factor
	independent of \(q\), the combined weight is
	\begin{equation}
		A_M=
		\frac{\rho^4\ell^{14}}{\sqrt{B C_a}}
		\left(\frac{\xi}{u}\right)^{3/2}
		\left(\frac{\xi}{(2+\xi^2)u}\right)^{7/2}.
		\label{eq:prefactors}
	\end{equation}
	This weight contains the Jacobian for \(q,a,\xi\), the one-loop
	size density and the incoming-gluon residues at equal sizes.
	For \(b_0=50/3\), the gradients at fixed \(M\) are
	\begin{equation}
		\begin{aligned}
			\Phi_q &=u\xi+b_0{\cal S}-u^2\left[
			\frac{2\ln u+1}{\ell}+\frac{b_0\ln u}{\ell^2}\right],\\
			\Phi_\xi&=u-\ell{\cal S}'.
		\end{aligned}
	\end{equation}
	The Hessian has entries
	\begin{equation}
		\begin{aligned}
			\Phi_{qq}&=u\xi-u^2\bigg[\frac{4\ln u+4}{\ell}
			+\frac{b_0(4\ln u+2)}{\ell^2}
			+\frac{2b_0^2\ln u}{\ell^3}\bigg],\\
			\Phi_{q\xi}&=u+b_0{\cal S}',\qquad
			\Phi_{\xi\xi}=-\ell{\cal S}''.
		\end{aligned}
	\end{equation}
	At 30 GeV the eigenvalues have opposite signs (approximately
	\(-75.75\) and \(21.33\)); the radial integration remains real.
	The leading shift of the two-coordinate stationary point is
	\(-H_\Phi^{-1}\nabla\ln(P_M W_a)\). The actual integrals in
	Eq.~\eqref{eq:shifted-integral} solve the separation stationarity
	nonlinearly at each real radius. The first non-Gaussian term for
	local integration in the imaginary separation direction is
	\(L_a^{(4)}/(8B_a^2)-5(L_a^{(3)})^2/(24B_a^3)\), with
	\(B_a=\partial_\xi^2 L_a\). This term characterizes the local Gaussian approximation at each
	radius rather than the uncertainty of the integrated rate. The two ways of treating \(P_M\) differ
	by less than 0.066 percentage points at the sampled masses.
	Increasing the radial quadrature from 48 to 96 nodes changes the
	shifted fractions by less than $4\times10^{-7}$ percentage points
	at $M=20,30,50\gev$. Restricting $m_c\rho\leq0.9$ rather than unity
	changes the shifted fractions by at most 0.243 percentage points.
	The local non-Gaussian correction ranges from $-1.65\%$ to $-1.21\%$
	in the integrand. For the finite-source prescription, the kernel is
	interpolated along real separation; the interacting massive propagator
	has not been analytically continued to the complex contour.
	
	For the fixed-energy cut let \(a=(1-\sqrt v)^2\) and
	\(d=(1+\sqrt v)^2\). The substitution \(w=at\) in
	Eq.~\eqref{eq:jn} gives
	\begin{equation}
		\begin{aligned}
			J_n(v)={}&a^{n-1/2}\sqrt d\,B(n-1,3/2)\\
			&\times{}_2F_1(-1/2,n-1;n+1/2;a/d),
		\end{aligned}
	\end{equation}
	and \(\int_0^1\dd v\,vJ_n(v)=2/[(n-1)n^2(n+1)^2(n+2)]\).
	The numerator is integrated with
	\(\sqrt v=2m/M+(1-2m/M)t^2\) to resolve the threshold. The recoil polynomial and its normalization are derived in Appendix~\ref{app:recoil-normalization}.
	
	\subsection{Numerical checks of the relative color integral}
	\label{app:colour-quad}
	For Eq.~\eqref{eq:haar-charm} we use the reduction of the normalized
	Haar measure in Ref.~\cite{Lu}. Write \(0\leq w,s\leq1\),
	\(0\leq\theta\leq\pi\), with measure
	\(2(1-w)\dd w\,\dd s\,\dd\theta/\pi\). Then
	\begin{align}
		|\Tr O|^2&=s(1+w+2\sqrt{w}\cos\theta),\nonumber\\
		\Tr(OO^\dagger)&=1+w .
	\end{align}
	At \(X=0\) the quadrature reproduces
	\({\cal O}_0=1\), \({\cal O}_3=7/320\) and
	\({\cal O}_4=7/640\). For strong attraction the measure concentrates
	near \(h=1\), giving \({\cal O}_4/{\cal O}_3\to1\). We tabulate
	\(\ln{\cal O}_j\) with 32 Gauss--Legendre nodes per angular variable
	and a spacing \(\Delta X=0.1\), and use cubic interpolation in \(X\).
	The common-saddle scan uses 96 radial nodes. Increasing to 40 angular
	and 144 radial nodes and halving \(\Delta X\) changes the fractions
	by less than \(3\times10^{-10}\) at \(M=20,35,50\gev\) for the
	tested masses and the two recoil choices. The cutoff is applied anew
	for each insertion mass. For the running insertion it is equivalent
	on this branch to \(\rho\leq1/m_0\).
	
	For the shifted calculation we keep the reference radial interval
	and find the root with positive curvature for each channel. At the
	same three masses, raising the radial order from 64 to 96 and the
	angular order from 32 to 40, while varying the differentiation step
	from \(0.001\) to \(0.0018\) in \(\xi\), changes \(F_c\) by less
	than \(4\times10^{-7}\) in the phase-space scan. The portion of an
	individual shifted integral coming from \(\xi_a<1\) is below
	\(4\times10^{-5}\) at these points. The mass grid, angular
	prescriptions and tag-count calculations are included in the
	accompanying numerical material.

	\subsection{Spectral representation of the local chiral correlator}
	\label{app:spectral}
	
	For the free, connected color-singlet scalar chiral correlator,
	the spectral density in Eq.~\eqref{eq:chiral-spectral} follows from
	\(\varrho_m(s)=(2\pi)^{-1}N_c\int\dd\Phi_2\,(s-2m^2)\),
	where the integrated two-body phase space is
	\(\sqrt{1-4m^2/s}/(8\pi)\). At nonzero Euclidean separation
	\(R\), the spectral representation gives
	\begin{equation}
		C_m(R)=\int_{4m^2}^{\infty}\dd s\,\varrho_m(s)
		\frac{\sqrt{s}}{4\pi^2R}K_1(\sqrt{s}R).
		\label{eq:spectral-euclidean}
	\end{equation}
	Possible polynomial subtractions in momentum space contribute
	only contact terms at \(R=0\). For \(m=0\), the change of
	variable \(t=\sqrt{s}R\) yields
	\(C_0(R)=N_c/(2\pi^4R^6)\), using
	\(\int_0^\infty\dd t\,t^4K_1(t)=16\). The normalized
	massive correlator is therefore
	\begin{equation}
		\begin{aligned}
			K_R(y)={}&\frac{1}{16}\int_{2y}^{\infty}\dd t\,t^4K_1(t)\\
			&\times\sqrt{1-4y^2/t^2}\left(1-2y^2/t^2\right)\\
			={}&\frac{y^4}{4}K_2^2(y),\qquad y=mR.
		\end{aligned}
		\label{eq:spectral-identity}
	\end{equation}
	The last equality also follows from the coordinate-space
	contraction in Eq.~\eqref{eq:euclideanCorr}. Numerically, the
	integral and Bessel expressions agree to better than \(10^{-10}\)
	in absolute value at the five rounded reference saddle geometries.
	The agreement checks the free local scalar projection independently
	of any model for the interacting instanton--anti-instanton spectral density.
	
	\subsection{Hard-CM recoil kernel}
	\label{app:recoil-normalization}
	
	The boost polynomial for the total-CM recoil follows from a Laplace transform of the weighted phase space. Write $g=n_g$ and $k=3$ for the light pairs. Let $C=2\pi$ and use the massless measure $\dd\mu(p)=\dd^3p/(2|\mathbf p|)$, with the common $2\pi$ factors suppressed. For a future-timelike Laplace variable $b$ the unweighted transform is $C/b^2$. The transform of a pair weighted by $(p+q)^2$ is $8C^2/(b^2)^3$, while that of a gluon weighted by $E^2$ in the hard center of mass is
	\begin{equation}
		C\left[-\frac{2}{(b^2)^2}+\frac{8b_0^2}{(b^2)^3}\right].
	\end{equation}
	Their product equals
	\begin{equation}
		8^k C^{2k+g}\sum_{j=0}^g \binom{g}{j}(-2)^{g-j}8^j
		\frac{b_0^{2j}}{(b^2)^{3k+2g+j}}.
	\end{equation}
	The inverse transform of $(b^2)^{-a}$ is
	\[
	\frac{(Q^2)^{a-2}\Theta(Q^0)\Theta(Q^2)}
	{2^{2a-1}\pi\Gamma(a)\Gamma(a-1)}.
	\] Multiplication by $b_0^{2j}$ corresponds to $2j$ derivatives with respect to $Q^0$. Factoring out $(Q^2)^{3k+2g-2}$ and using $(Q^0)^2/Q^2=1+h$ yields a polynomial in $h$. After extracting the common factor $8^k C^{2k+g}/[2^{2a_0-1}\pi]$, we obtain the unnormalized coefficients by expanding
	\begin{equation}
		\begin{aligned}
			&\sum_{j=0}^g\sum_{l=0}^j
			\binom{g}{j}(-2)^{g-j}8^j\\
			&\quad\times\frac{(2j)!\,2^{2j-2l}(1+h)^{j-l}}
			{4^j(2j-2l)!l!(a-2-2j+l)!(a-1)!},
		\end{aligned}
	\end{equation}
	where $a_0=3k+2g$ and $a=a_0+j$. Writing the coefficients as $d_i$, we use $B_g(h)=\sum_i d_i h^i/d_0$. The massless phase-space mean of the product of dimensionless pair invariants and squared gluon energies, $\prod(s_{a\bar a}/M^2)\prod(E_g/M)^2$, for $N=2k+g$ legs, is
	\begin{equation}
		C_{k,g}=8^k4^{N-a_0}\Gamma(N)\Gamma(N-1)d_0.
	\end{equation}
	We use this normalization for the light branch with $k=3$ and the
	massless reference of the open branch with $k=4$. In the latter case,
	the massive-map Jacobian and the replacement $s_c\mapsto s_c-2m_c^2$
	give the massive numerator. Dividing the resulting dimensionless
	weight by its Poisson-averaged kernel yields the conditional open-branch
	distribution. For a purely fermionic weight with $k$ disjoint pairs,
	the massless mean is $2^k/[(N)_k(N-1)_k]$, with $(a)_k$ the rising
	factorial. Independent massive RAMBO calculations at $20$ and $50$ GeV
	reproduce the total-CM kernels within approximately 2.2 Monte Carlo
	standard errors. The checked 64- and 96-node kernel integrals differ
	by less than $10^{-14}$ in absolute value.
	
	At $M=20$ and $50\gev$, respectively, the Poisson-averaged
	phase-space kernels are 0.3584 and 0.7868, the fermionic kernels
	0.2349 and 0.7135, and the hard-CM gluonic kernels 0.1198 and
	0.5545. For the latter prescription, the shifted primary-charm
	fraction rises from $1.15\%$ to $20.11\%$, while the conditional
	mean gluon multiplicity rises from 3.97 to 6.24. These values
	complement the mass dependence shown in Fig.~\ref{fig:model-spread}.
	
	\section{Monte Carlo generation}
	\label{app:mc}
	\subsection{Production weights and importance sampling}
	
	The reference signal mass and rapidity distribution is obtained from
	\begin{equation}
		\frac{\dd\sigma_I}{\dd M\,\dd Y}\propto
		\frac{\hat\sigma_{\rm KKS}(M)}{M}
		[x_1g(x_1,\mu^2)][x_2g(x_2,\mu^2)],
		\label{eq:pdf-weight}
	\end{equation}
	where \(x_{1,2}=M e^{\pm Y}/\sqrt s\), \(Y\) is the hard-system
	rapidity, and \(\mu/\gev=1.60+0.05(M/\gev-20)\). The KKS cross sections are interpolated on logarithmic axes. We
	use six 5-GeV mass strata, sampling with density proportional to
	\(M^{-3}\) in each. The A14 proton PDF and shower scale $\mu$ are common to both branches.
	The reference cross sections at masses 15.7, 22.9, 29.7, 40.8 and
	56.1 GeV are $5.147\times10^7$, $4.916\times10^6$,
	$9.868\times10^5$, $1.110\times10^5$ and $1.105\times10^4$ pb,
	respectively. At the checked midpoints, interpolated kernels and
	saddle coefficients agree with direct evaluations within 0.108\%
	and 0.0073\%, respectively.
	
	The original rapidity proposal is a truncated Gaussian; the improved
	proposal uses the luminosity on 1,024 intervals of the scaled rapidity
	range with a $10^{-6}$ uniform admixture. Both use the factor
	$[x_1g_1][x_2g_2]/q_Y$, where $q_Y$ is the actual rapidity proposal
	density. The checked rapidity luminosities agree within
	$1.1\times10^{-6}$ relatively.
	
	For the massive branch, all massless RAMBO three-momenta are
	rescaled by a common \(x\) such that \(\sum_i E_i=M\), with
	\(E_i=\sqrt{x^2(E_i^{(0)})^2+m_i^2}\). For \(N\) partons the
	Jacobian is
	\begin{equation}
		J_{\rm ps}=x^{2N-3}\prod_i\frac{x E_i^{(0)}}{E_i}
		\frac{M}{\sum_i (x E_i^{(0)})^2/E_i}.
		\label{eq:massive-rambo}
	\end{equation}
	We normalize the three momentum weights to their corresponding
	massless means and divide the massive open weight by its
	Poisson-averaged kernel for the conditional branch. The kernel
	therefore enters the physical production coefficient only once.
	For the weighted recoils, the improved sampler mixes uniform phase
	space (0.25), a pair-invariant density (0.30), and a pair-and-gluon-energy
	density (0.45), using normalized sequential two-body proposals. If $R_1$
	and $R_2$ are the latter densities relative to uniform, the proposal
	correction is $(0.25+0.30R_1+0.45R_2)^{-1}$. The flat model uses only
	the original sampler, whereas the two weighted recoil models average
	the independently corrected original and improved estimates with equal
	shares. Each stratum enters through its mean contribution, retaining
	failed proposals in the denominator.
	
	\subsection{Showering, decays and sample sizes}
	
	The PYTHIA 8.318 simulations use the \texttt{pythia8mc} 8.318.3
	interface, A14 (\texttt{Tune:pp = 21}) and proton PDF setting 13
	for the external signal. The inelastic background uses
	\texttt{SoftQCD:inelastic = on} with A14 and Monash (14), as described
	in Sec.~\ref{sec:simulation}.
	We keep parents with proper decay length \(c\tau>9\) mm undecayed
	and accept charged final particles that are stable or have
	\(c\tau\geq90\) mm. In both branches and background tunes the
	right-sign neutral-\(D\) branching fraction is enhanced from
	\(B_D=0.03947\) to \(B_D'=0.60\), with other branching fractions
	rescaled proportionally. The event correction is
	\begin{equation}
		w_D=\left(\frac{B_D}{B_D'}\right)^{n_{K\pi}}
		\left(\frac{1-B_D}{1-B_D'}\right)^{n_{\rm other}} .
		\label{eq:decay-weight}
	\end{equation}
	The two counts include all affected neutral-\(D\) decays (also from
	beauty), irrespective of whether the event carries a prompt tag.
	The same correction therefore applies to the inclusive and tagged counts.
	The reweighted background branching fractions are
	$0.03892\pm0.00063$ (A14) and $0.03980\pm0.00079$ (Monash).
	
	The design sample contains 50,000 proposals per branch in ten blocks,
	of which 99,962 yield valid events. The independent validation cohorts
	contain 100,000 light and 100,000 open proposals in the first, and
	120,000 light and 80,000 open proposals in the second, with 20 blocks
	per cohort. Their valid-event counts are 199,930 and 199,916.
	The cohorts use distinct random seeds (960 new per-stream seeds,
	with no overlap with the recorded earlier seeds). The hard-mass strata
	are populated differently to improve sampling in the second cohort;
	within a stratum the samplers are allocated equal shares. The two
	physical integrals are estimated separately and then averaged with
	equal exposure. Exact stratum allocations, seeds and decay tables
	are retained with the simulation records.
	
	\section{Validation of the charm-tag prediction}
	\label{app:validation}
	\subsection{Kinematic matching and statistical uncertainties}
	
	For each cell, let $\mathbf f$ be the vector of the three kinematic
	variables in Eq.~\eqref{eq:matched-mc}, linearly rescaled to $[-1,1]$.
	For hypothesis $h$ with normalized training cell weights $p_i^{(h)}$,
	the target $\mathbf t$ is the arithmetic mean across the 15 hypotheses
	of their within-cell weighted feature means. The frozen coefficient
	minimizes
	\begin{equation}
		\ln\left(\sum_i p_i^{(h)} e^{\boldsymbol\theta\cdot\mathbf f_i}\right)
		-\boldsymbol\theta\cdot\mathbf t+\frac{0.1}{2}|\boldsymbol\theta|^2.
	\end{equation}
	The fit uses only inclusive kinematics. In the validation sample we
	recompute the inclusive normalization in each cell to estimate its
	conditional tag probability, keeping both the coefficients and target
	cell masses fixed. For comparison, direct transport uses the training
	normalizations and a single normalization over the support. We assess
	balance using the maximum pairwise standardized mean difference (SMD),
	defined as the absolute difference in weighted means divided by the
	square root of the average of their weighted variances, and the maximum
	distance between weighted marginal cumulative distribution functions
	(CDFs), taking the maximum over the three features. The design requires
	a maximum SMD of 0.25 or less and at least 20 effective inclusive events
	per cell. The effective sample size (ESS) is $(\sum_i w_i)^2/\sum_i w_i^2$
	with the final weights. These criteria test the selected track variables,
	not equality of the full joint distributions.
	
	Restricting the high-isotropy sample to common support reduces the
	maximum SMD from 0.346 to 0.227. Cell-only matching gives 0.162,
	continuous matching 0.170 and direct transport 0.245, with maximum
	CDF distances 0.092, 0.115 and 0.128, respectively (0.158 before matching).
	For the frozen continuous estimator the minimum inclusive and tagged
	ESS across the 15 hypotheses are 352.1 and 76.3, and 11 hypotheses
	have a tagged ESS of at least 100. The minimum inclusive ESS per cell
	is 56.6. For the two validation cohorts separately, the maximum SMD is
	0.224 and 0.163. The combined maximum SMD has a pointwise 95\%
	bootstrap percentile interval $[0.127,0.266]$.
	We estimate statistical errors by resampling 20 blocks independently
	within each cohort, using 2,000 replicates with common block
	multiplicities across hypotheses. The errors and percentile intervals
	are conditional on the fixed matching design, realized sample
	allocation and event model.
	
	The suppression ratios for the two intermediate choices of spectrum
	and saddle, in the order of the recoil models in
	Table~\ref{tab:spectrum-tags}, are $13.07\pm0.82$, $17.19\pm1.34$ and
	$26.52\pm1.83$ for the fixed spectrum with shifted saddle, and
	$7.17\pm0.36$, $9.48\pm0.66$ and $14.33\pm0.89$ for the modified
	spectrum with common saddle. For the fixed-spectrum, common-saddle
	prediction, the pointwise 95\% percentile intervals are 6.19--7.72,
	7.86--10.35 and 11.97--15.43. With both modifications they become
	12.44--15.44, 15.91--21.49 and 25.18--32.51. The errors throughout
	are Monte Carlo statistical errors at fixed semiclassical model and
	reconstruction prescription.
	
	\subsection{Separate event sample for angular and insertion-mass variations}
	\label{app:aux-weights}
	The sample for Table~\ref{tab:orientation-tags} has six independent
	streams of 100,000 proposals in each branch. The three signal cells
	contain 43,128 open-branch and 34,843 insertion-branch records. The
	mass proposal is proportional to \(M^{-3}\) throughout the full
	interval and the rapidity proposal is a truncated Gaussian of
	width \(1.75\). We use the stored KKS, physical decay and differential
	recoil weights. In each event, let \(K(M)\) be the
	multiplicity-averaged cut and
	\(R(M)=I_0(M)/I_1(M;K=1)\) the ratio in the chosen angular prescription.
	Then \(F=K/(K+R)\). For the fixed spectrum, the open branch receives
	the factor \(F/K\) multiplying its unnormalized massive event weight,
	and the insertion branch receives \(1-F\). The one-pair reference
	uses \(1/K\) on the open branch. These factors give the appropriate
	conditional momentum distribution without counting the cut twice.
	The two branch exposures are equal. We interpolate \(R\) and \(K\)
	on a \(0.5\gev\) mass grid.
	
	For uncertainty propagation in this sample, an event of weight \(w_i\)
	in cell \(j\) contributes \(g_j w_i(T_i-t_j)/\sum_{l\in j}w_l\)
	to the linearized fluctuation of the matched probability, where \(t_j\)
	is its weighted cell mean. We sum the sample variances of these
	contributions separately for the two fixed branch exposures, including
	the zero contribution of unselected proposals. We retain the covariance
	on common events when forming the ratios. This calculation measures
	the sampling uncertainty conditional on the specified signal model.

	\subsection{Secondary charm and background statistics}
	The recorded ancestry identifies shower charm as the origin of all
	21 accepted light-branch candidates on the common support. They
	belong to 19 tagged events; none are observed in the two lowest hard-mass
	intervals. For the fixed-spectrum, common-saddle calculation the
	light-branch tagged ESS is 3.83, 1.63 and 5.47 for the three recoil
	models. For the modified-spectrum, shifted-saddle calculation these
	values are 3.74, 1.63 and 4.99; the largest individual event accounts
	for 37.0\%, 76.8\% and 37.4\% of the light-branch tagged weight,
	respectively. The corresponding light-branch contributions to the total
	tag probability are $(12.02\pm5.77)\times10^{-6}$,
	$(18.32\pm14.17)\times10^{-6}$ and $(5.86\pm2.40)\times10^{-6}$.
	The low effective counts preclude interpreting the bootstrap intervals
	as upper bounds on unobserved contributions.
	
	For A14 and Monash, respectively, 146,898 and 75,193 background
	events pass the inclusive selection, with 2,132 and 1,188 raw tags.
	The high-isotropy subsets contain 7,176 and 3,884 events, with 151
	and 111 raw tags and effective tag counts of 46.7 and 65.3.
	For low isotropy ($D<0.15$) the unmatched tag probabilities are
	$(0.0968\pm0.0037)\%$ and $(0.1124\pm0.0059)\%$, and for
	intermediate isotropy ($0.15\leq D<0.30$) they are
	$(0.1314\pm0.0093)\%$ and $(0.1264\pm0.0122)\%$.
	The inclusive and high-isotropy probabilities are given in the main
	text. These rates are not matched signal--background probabilities.
	
	\subsection{Reconstruction variations and template comparison}
	\label{app:reconstruction}
	
	For an accepted $D^0$ candidate with daughter efficiencies $\epsilon_K$ and $\epsilon_\pi$, the event response is $1-\prod_{d}(1-\epsilon_{K,d}\epsilon_{\pi,d})$ over accepted candidates. We use ideal reconstruction, uniform single-track efficiencies 0.90 and 0.80, and the illustrative kinematic response
	\begin{equation}
		\begin{aligned}
			\epsilon(p_T,\eta,d_0)={}&\left[0.78+0.17\left(1-e^{-(p_T-0.5)/0.8}\right)\right]\\
			&\times\left[1-0.12\left(\frac{|\eta|}{2.5}\right)^2\right] e^{-|d_0|/0.8},
		\end{aligned}
	\end{equation}
	clipped to the interval $[0,1]$, with $p_T$ in GeV and $d_0$ in mm. The illustrative coefficients modify the accepted-candidate response while holding the track selection and classifier fixed; they are not derived from ATLAS efficiency measurements.
	
	We also examine how the original design sample changes under a
	marginal multiplicity weight derived from the digitized ATLAS
	template. The weight shifts the mean charged-track multiplicity of the
	phase-space one-pair reference from 10.986 to 12.061, compared with
	12.077 in the digitized template. However, the comparison before and
	after reweighting retains only two common cells and does not satisfy
	the mean-balance criterion. Agreement in this marginal distribution
	alone is insufficient to establish the joint classifier response or
	reproduce Sherpa hadronization. We therefore use the independent
	fixed-spectrum, common-saddle rates and a fixed background probability
	in the conditional likelihood analysis of Fig.~\ref{fig:tags}.

\end{document}